\documentclass[a4paper,11pt]{article}
\usepackage{jheppub}
\usepackage{bm}
\usepackage{booktabs}
\usepackage{graphicx}
\usepackage{xcolor}
\usepackage{multirow}
\usepackage{slashed}
\usepackage{amssymb}
\usepackage{comment}

\newcommand{\mt}{m_\tau}
\newcommand{\me}{m_e}
\newcommand{\eps}{\varepsilon}
\newcommand{\Tr}{\mathrm{Tr}}
\newcommand{\tautau}{\tau^+\tau^-}
\newcommand{\gaga}{\gamma\gamma}
\newcommand{\ee}{e^+e^-}
\newcommand{\nv}{\hat n_v}
\newcommand{\Hm}{\mathcal H}
\newcommand{\Dr}{\mathcal D}

\title{
Polarized  photons and \texorpdfstring{$\tau$}{tau}-pair spin correlations as a probe of dipole moments in single-tag two-photon collisions at Belle~II
}
\author[a]{Yu-Chen Guo}
\emailAdd{ycguo@lnnu.edu.cn}
\affiliation[a]{Center for Theoretical and Experimental High Energy Physics, 
Department of Physics, Liaoning Normal University, Dalian 116029, China}
\author[b]{Peng-Cheng Lu}
\affiliation[b]{School of Physics, Shandong University, Jinan, Shandong 250100, China}
\emailAdd{pclu@sdu.edu.cn}
\author[b]{Zong-Guo Si}
\emailAdd{zgsi@sdu.edu.cn}

\abstract{
In single-tag $\ee\to\ee\tautau$ at Belle~II, the scattering plane of the detected beam lepton defines the direction of linear polarization of the virtual photon and provides an azimuthal reference for the spin state of the $\tau$ pair.
Using the full helicity density matrices of both photons, we study this spin state and its linear response to the magnetic and electric dipole couplings.
The spin correlations vary more strongly with the production azimuth than the rate, allowing azimuthal selections to enhance the entanglement of the $\tau$ pairs.
The concurrence reaches $0.33$ for pairs produced perpendicular to the tag plane, compared with at most $0.024$ in the inclusive endcap samples.
Near threshold, all four tag samples satisfy the CHSH-violation criterion.
In the $\pi\pi$ decay channel, the slope of the pion opening-angle distribution witnesses entanglement and probes the $a_\tau^{NP}$.
A triple product of the two pion directions and the $\tau^-$ direction probes the electric dipole moment $d_\tau$ through its mean, which vanishes in the Standard Model after integration over azimuthal angle.
We obtain projected statistical uncertainties of $6.3\times10^{-18}\,e$\,cm on $d_\tau$ and $1.2\times10^{-3}$ on $a_\tau^{NP}$ for an integrated luminosity of $50~\mathrm{ab}^{-1}$.
Single-tag two-photon production provides a complementary probe of the $\tau$ dipole moments to measurements at timelike momentum transfer in $\ee\to\tautau$.
}

\begin{document}
\maketitle

\section{Introduction}
\label{sec:intro}
The magnetic and electric dipole moments of the $\tau$ lepton parametrize its electromagnetic interaction
beyond the pointlike Dirac coupling. In the Standard Model (SM) the anomalous magnetic dipole moment (AMDM)
$a_\tau=(g_\tau-2)/2$ arises from loop corrections and amounts to
$a_\tau=(117717.1\pm3.9)\times10^{-8}$~\cite{Keshavarzi:2019abf}, dominated by the one-loop QED term
$\alpha/2\pi$. Contributions of heavy new physics to the anomalous moment of a lepton typically scale with the
square of its mass, so that $a_\tau$ is about $m_\tau^2/m_\mu^2\approx280$ times more sensitive to them than
the muon anomaly~\cite{Eidelman:2007sb}. An electric dipole moment (EDM) $d_\tau$ violates P and T, and
hence CP. Its SM value is of order $10^{-37}\,e$\,cm~\cite{Yamaguchi:2020eub}, so a measurable $d_\tau$ would
signal a source of CP violation beyond the SM.

DELPHI used two-photon production of $\tau$ pairs at LEP2 to constrain $-0.052<a_\tau<0.013$ and
$|d_\tau|<3.7\times10^{-16}\,e$\,cm at 95\% confidence level (CL)~\cite{DELPHI:2003nah}. At the LHC,
photon-induced $\tau$ pairs have been observed in ultraperipheral PbPb collisions and used to constrain the
dipole moments~\cite{ATLAS:2022ryk,CMS:2022arf,ATLAS:2026wrz}. In $pp$ collisions, CMS obtained $-0.0042 < a_{\tau} < 0.0062$
and $|d_\tau|<2.9\times10^{-17}\,e$\,cm at 95\% CL~\cite{CMS:2024qjo}.
Belle measured the electric dipole form factor in
$\ee\to\tautau$ at the timelike point $q^2=s$ and found $\mathrm{Re}\,d_\tau=(-0.62\pm0.63)\times10^{-17}\,e$\,cm
and $\mathrm{Im}\,d_\tau=(-0.40\pm0.32)\times10^{-17}\,e$\,cm~\cite{Belle:2021ybo}. The imaginary part reflects
the absorptive part that the form factor can develop at timelike momentum transfer. Relating such measurements
to the static moment requires assumptions about the $q^2$ dependence of the vertex, so processes with spacelike
or nearly real photons provide a complementary probe.

Photon polarization supplies angular information beyond the total rate. The coherent photons radiated by a
heavy nucleus are linearly polarized along their transverse momenta and produce $\cos2\Delta\phi$ and $\cos4\Delta\phi$
modulations of lepton pairs in ultraperipheral collisions, where $\Delta\phi$ is the angle between the total and the
relative transverse momenta of the pair~\cite{Li:2019yzy}. STAR has observed a large $\cos4\Delta\phi$ modulation in
$\ee$ production~\cite{STAR:2019wlg}. For $\tau$ pairs, the magnetic and electric dipole moments contribute to
the $\cos2\Delta\phi$ modulation with similar magnitudes~\cite{Shao:2023bga}. The photons radiated by the beam leptons
of an $\ee$ collider are linearly polarized as well~\cite{Budnev:1975poe}. In untagged events, in which neither
scattered lepton is detected, transverse-momentum-dependent factorization then predicts $\cos2\Delta\phi$,
$\sin2\Delta\phi$ and $\cos4\Delta\phi$ asymmetries of $\gaga\to\tautau$, which have been used to project constraints on $a_\tau$ and
$d_\tau$ at the Super Tau-Charm Facility~\cite{Shao:2025xwp}. Measuring $\Delta\phi$, however, requires both $\tau$
momenta, including the small total transverse momentum of the pair, and the neutrinos from the $\tau$ decays
make this difficult. This motivates a complementary configuration in which one scattered beam lepton is
detected.

In a single-tag event, the detected lepton determines the four-momentum of the photon emitted from its beam,
including its virtuality $Q^2$, together with the lepton scattering plane. The polarization of this spacelike
photon is described by a $3\times3$ helicity density matrix. Its transverse block describes linear polarization
in the lepton scattering plane, with a degree fixed by the lepton kinematics that approaches unity when the
photon carries a small fraction of the lepton energy. In addition, the photon has a longitudinal component that
interferes with the transverse ones. The transverse--longitudinal and transverse--transverse interferences can
produce $\cos\chi$ and $\cos2\chi$ modulations, respectively, where $\chi$ is the azimuth of a produced lepton about the photon
axis measured from the tag plane (figure~\ref{fig:process}(b)). In leading-order QED they correspond to the
structure functions $F_A^\gamma$ and $F_B^\gamma$ of the photon~\cite{Nisius:1998ue}, which OPAL, DELPHI and L3
measured in single-tag $\mu^+\mu^-$ production~\cite{OPAL:1999rcd,DELPHI:2000uoh,L3:1998ijt}. For $\tau$ pairs
the tag thus supplies the reference plane directly, without the total transverse momentum of the pair.

The $\tau$ spins provide a second source of information, which the $\tau$ decays make measurable. In $\ee$
annihilation, simple and optimal CP-odd observables built from the decay distributions probe the 
interference between the SM and EDM at Belle~II and BEPC-II
energies~\cite{Bernreuther:2021elu,Bernreuther:2021uqm,Lu:2025heu}. The optimal observables of
ref.~\cite{Lu:2025heu}, which use the full decay kinematics, also cover the $\gamma^*/Z$-mediated process, the weak
dipole moment and $a_\tau$. 
Transverse spin moments at the $Z$ pole have been proposed to constrain the weak and
electromagnetic EDMs~\cite{Du:2026ynu}.
 For photon fusion, the dipole effects on the spin correlations of
$\gaga\to\tautau$ have been computed~\cite{Banerjee:2023qjc,Korchin:2025vzx}. The same spin correlations characterize the quantum
state of the pair. Entanglement and Bell nonlocality in $\ee\to\tautau$ at Belle~II have been studied in
ref.~\cite{Ehataht:2023zzt}, the spin correlations of $\gaga\to\tautau$ have been computed at next-to-leading order
in the electroweak interaction and show an entangled configuration near threshold~\cite{Lu:2025hwy}, and related
quantum-information measures have been studied for fermion pairs in polarized $\ee$
annihilation~\cite{Guo:2026yhz} and for photon pairs at lepton colliders~\cite{Cheng:2026ktp}. The single-tag
configuration combines such spin observables with a measured reference plane and finite photon virtuality.

We address three questions in this paper: how the SM spin state of the $\tau$ pair varies with the production azimuth $\chi$,
which spin--angular moments respond linearly to the dipole couplings, and how these structures appear in the
decay channel $\tau^-\tau^+\to\pi^-\nu_\tau\,\pi^+\bar\nu_\tau$. Both the SM simulation and the dipole responses
keep the lepton tensors of the two beams, and hence the full polarization of both photons. The spin-weighted
azimuthal moments resolve correlations that are absent from the spin-summed rate. Since each pion analyzes the
spin of its parent $\tau$ with unit analyzing power, the pion angular moments in the $\tau$ rest frames map
directly onto the spin coefficients: the trace of the correlation matrix becomes an opening-angle entanglement
witness, and its antisymmetric transverse part a triple product that responds to the electric coupling.
We estimate the statistical precision that these two moments reach at Belle~II.

The paper is organized as follows. Section~\ref{sec:formalism} is the theoretical framework,
and section~\ref{sec:sim} describes the simulation, the detector
model and the tag selections. Section~\ref{sec:tau} presents the SM spin state at the $\tau$ level and its linear
response to the dipole couplings. 
In section~\ref{sec:pipi}, we translate the spin correlations to pion angular distributions and estimate the  
statistical sensitivity to the dipole moments. Section~\ref{sec:concl} summarizes the results. 
Appendices~\ref{app:rho}--\ref{app:dstruct_tags} provide technical details and
additional numerical results.

\section{Theoretical framework}
\label{sec:formalism}

In this section, we use the full helicity density matrices of both photons to describe the
azimuthal dependence of the single-tag cross section and the $\tau$-pair
spin correlations. The $\tau$ dipole couplings enter only through the hard
helicity amplitudes.

\begin{figure}[t]
\centering
\includegraphics[width=0.95\textwidth]{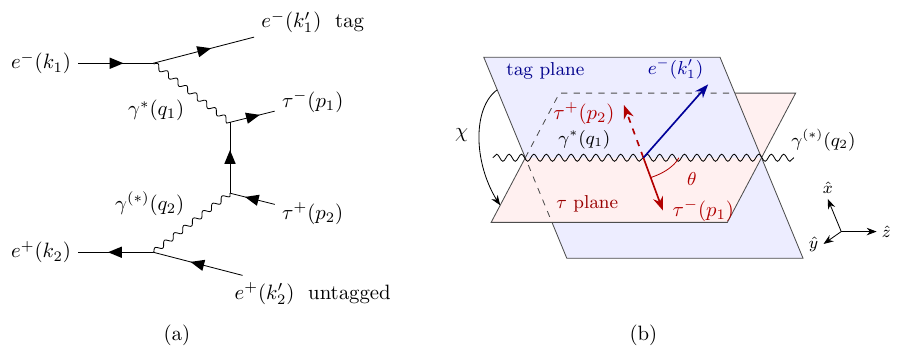}
\caption{(a) One of the two two-photon-fusion diagrams of $\ee\to\ee\tautau$, shown for an $e^-$ tag. The
second diagram exchanges the two photon vertices on the $\tau$ line. (b) The two-photon rest frame. 
The tag plane, spanned by the tagged-photon axis $\hat z$ and the
tagged lepton, whose transverse momentum defines $\hat x$, and the $\tau$ plane, which contains the
back-to-back $\tau$ pair, intersect along $\hat z$. The azimuth $\chi$ of the $\tau^-$ about $\hat z$ is the
angle between the two planes, measured from the tag side, and $\theta$ is the polar angle of the $\tau^-$.
}
\label{fig:process}
\end{figure}

\paragraph{Photon density matrices}
We study the process
\begin{align}
e^-(k_1)\,e^+(k_2)\to e^-(k_1')\,e^+(k_2')\,\tau^-(p_1,s_1)\,\tau^+(p_2,s_2)
\end{align}
through the fusion of two photons with momenta $q_i=k_i-k_i'$ and virtualities $Q_i^2=-q_i^2$ ($i=1,2$), as
shown in figure~\ref{fig:process}(a). Let $s=(k_1+k_2)^2$ be the squared center-of-mass (c.m.) energy and
$W=[(p_1+p_2)^2]^{1/2}$ the invariant mass of the $\tau$ pair. Summed over the spins of the final-state leptons
and averaged over the beam spins, the cross section is
\begin{align}
d\sigma&=\frac{1}{2s}\cdot\frac14\cdot\frac{e^8}{Q_1^4Q_2^4}\,\Tr R\;d\Phi_4,\label{eq:xsec}
\end{align}
with
\begin{align}
R_{ij}&=\sum_{a,a',b,b'}\varrho^{(1)}_{aa'}\varrho^{(2)}_{bb'}\,M_{ab;i}\,M^*_{a'b';j},\label{eq:R}
\end{align}
where $e$ is the positron charge and $d\Phi_4$ the four-body phase space. Here $M_{ab;i}$ is the helicity
amplitude of $\gamma^*\gamma^*\to\tautau$ for photon helicities $a,b\in\{+,-,0\}$ and $\tau$-pair spin
state $i$, and the $3\times3$ matrix $\varrho^{(1)}$ ($\varrho^{(2)}$) is the density matrix of photon 1
(2), obtained by projecting the tensor of the corresponding lepton line onto the photon polarization
vectors~\cite{Budnev:1975poe}. Thus $R$ is the unnormalized spin density matrix of the $\tau$ pair, and $\Tr R$ is
proportional to the rate. Both lepton tensors are kept exactly, including the electron mass, which sets the
minimum virtuality of the untagged photon.

For a lepton line with incoming momentum $k$, outgoing momentum $k'$ and $q=k-k'$, the spin-summed tensor is
$L^{\mu\nu}=4[k^\mu k'^\nu+k'^\mu k^\nu-g^{\mu\nu}(k\cdot k'-\me^2)]$, with $\me$ the electron mass and
$k\cdot k'-\me^2=Q^2/2$. We evaluate it in the two-photon rest frame, in which both photons move along the $\hat z$ axis
and the incoming lepton has transverse momentum $k_T$ and azimuth $\phi$ about
$\hat z$. With the polarization
vectors $\eps_a$ ($a=\pm,0$) of appendix~\ref{app:rho}, 
the density matrix is
\begin{equation}
\varrho_{ab}=\eta_a\eta_b\big[8(\eps_a^*\cdot k)(\eps_b\cdot k)-2Q^2\,\eps_a^*\cdot\eps_b\big].
\end{equation}
Its transverse diagonal elements are $\varrho_{++}=\varrho_{--}=2D$ with $D\equiv2k_T^2+Q^2$, so that
$2D=\tfrac12\Tr_T\varrho$, where $\Tr_T$ is the trace over the two transverse helicities. Normalized by this
value, the matrix reads, in the order $(+,-,0)$,
\begin{equation}
\frac{\varrho}{2D}=
\begin{pmatrix}
1 & -Pe^{-2i\phi} & -\kappa e^{-i\phi}\\
-Pe^{2i\phi} & 1 & \kappa e^{i\phi}\\
-\kappa e^{i\phi} & \kappa e^{-i\phi} & 2P+\delta_m
\end{pmatrix},
\label{eq:rho}
\end{equation}
with
\begin{equation}
P=\frac{2k_T^2}{D},\quad \delta_m=\frac{4\me^2}{D},\quad \kappa=\sqrt{P(1+P+\delta_m)} .
\label{eq:rhopar}
\end{equation}
The parameters have a direct physical meaning. The transverse block describes linear polarization of degree $P$
in the lepton scattering plane, spanned by $\hat z$ and $\bm k_T$, whose orientation enters through the phases
$e^{\pm2i\phi}$. A spacelike photon also carries longitudinal polarization, with weight $2P+\delta_m$, where
$\delta_m$ arises from the electron mass, and its interference with the transverse polarizations has strength $\kappa$
and carries the phases $e^{\pm i\phi}$.

In the limit of a real target photon, $q_2^2=0$, these parameters take a familiar form. The on-shell conditions
of the tagged lepton line then give
\begin{equation}
k_T^2=\frac{Q_1^2(1-y)}{y^2}-\me^2,
\label{eq:kT}
\end{equation}
with the Lorentz-invariant energy fraction $y\equiv(q_1\cdot q_2)/(k_1\cdot q_2)$, and for massless electrons at
fixed $0<y<1$ the parameters of eq.~\eqref{eq:rhopar} for photon 1 reduce to
\begin{equation}
P\to\epsilon(y)\equiv\frac{2(1-y)}{1+(1-y)^2},
\qquad
\delta_m\to0,
\qquad
\kappa\to\sqrt{\epsilon(y)[1+\epsilon(y)]}.
\label{eq:epsy}
\end{equation}
Here $\epsilon(y)$ is the polarization parameter of deep-inelastic scattering, the ratio of the longitudinal to
the transverse photon flux. In this limit it also equals the degree of linear polarization, which approaches
unity for $y\to0$. The simulation evaluates eq.~\eqref{eq:rho} event by event with both photon virtualities, the
electron mass and the exact lepton kinematics, so that this limit serves for orientation.

\paragraph{Azimuthal harmonics from the tagged-photon polarization}
For definiteness we take photon 1 to be tagged and suppress its index in $(q,Q^2,\phi,P,\kappa,\delta_m)$. To
separate the dependence on its polarization while keeping both photon density matrices in full, we define the
tagged-photon matrix
\begin{equation}
\Hm_{aa'}=
\sum_{b,b'}\varrho^{(2)}_{bb'}\,
\Tr_{\tau\tau}\!\left[
M_{ab}M^\dagger_{a'b'}\,\Sigma
\right],
\label{eq:H}
\end{equation}
where $M_{ab}$ is the four-component amplitude vector in the $\tau$-pair spin space and the trace acts on that
space. The Hermitian operator $\Sigma$ on this space selects the observable. The $4\times4$ identity gives the
spin-summed rate, a Fano operator such as $\sigma_i\otimes\sigma_j$ gives a spin-weighted rate, and the decay
operators of section~\ref{sec:sim} give the joint decay distribution. Eq.~\eqref{eq:R} then gives
\begin{equation}
\Tr_{\tau\tau}(R\Sigma)
=\sum_{a,a'}\varrho_{aa'}\Hm_{aa'}
=\Tr_{\gamma_1}(\varrho\Hm^T),
\label{eq:H_contraction}
\end{equation}
where the last trace runs over the tagged-photon helicities and the transpose follows from the index ordering in
eq.~\eqref{eq:R}. The terms with $b\ne b'$ in eq.~\eqref{eq:H} retain the coherence of the untagged photon and its correlations with the tagged one.

We evaluate the amplitudes in the two-photon c.m.\ frame with the $+z$ axis along $\bm q_1$ and with transverse
axes chosen such that the $\tau^-$ momentum lies in the $xz$ plane with a nonnegative $x$ component. In this frame
the azimuth $\chi$ of the $\tau^-$ about $+z$, measured from the tag-lepton plane (figure~\ref{fig:process}(b)),
equals $-\phi$ modulo $2\pi$. Inserting eq.~\eqref{eq:rho} into eq.~\eqref{eq:H_contraction} gives
\begin{align}
\frac{\Tr(R\Sigma)}{4D}=&\sigma_T+\big(P+\tfrac12\delta_m\big)\sigma_L  \nonumber \\
&+P\,\sigma_{TT}\cos2\chi+\kappa\,\sigma_{TL}\cos\chi  \nonumber  \\
&+P\,\sigma'_{TT}\sin2\chi+\kappa\,\sigma'_{TL}\sin\chi,
\label{eq:sf}
\end{align}
with
\begin{align}
\sigma_T&=\tfrac12(\Hm_{++}+\Hm_{--}),& \sigma_L&=\Hm_{00},\nonumber\\
\sigma_{TT}&=-\mathrm{Re}\,\Hm_{+-},& \sigma_{TL}&=-\mathrm{Re}\,(\Hm_{+0}-\Hm_{-0}),\label{eq:sfdef}\\
\sigma'_{TT}&=\mathrm{Im}\,\Hm_{+-},& \sigma'_{TL}&=\mathrm{Im}\,(\Hm_{+0}+\Hm_{-0}).\nonumber
\end{align}
Here $\sigma_T$ and $\sigma_L$ are the transverse and longitudinal contributions. 
The transverse--longitudinal (T--L) interference, weighted by $\kappa$, produces the first harmonics, and the
transverse--transverse (T--T) interference, weighted by $P$, produces the second. In each harmonic the cosine and
sine terms select the real and imaginary parts of the interference. For the spin-summed rate of lepton pairs in
the real-target limit, $\sigma_{TL}$ and $\sigma_{TT}$ correspond to the structure functions $F_A^\gamma$ and
$F_B^\gamma$ of ref.~\cite{Nisius:1998ue}.

The sine terms are odd under reflection in the tag plane, $\chi\to-\chi$. For a reflection-symmetric selection
they therefore vanish in the spin-summed rate of parity-conserving interactions,
whereas spin-weighted sine moments survive, because the reflection also acts on the spin components. 
Consider the exchange of the
momenta and spins of the $\tau^-$ and the $\tau^+$ in the hard process at fixed photon momenta and
polarizations. This is the charge conjugation of the $\tau$ pair, and it leaves the squared amplitude unchanged,
because the two-photon state is C even and the QED and dipole couplings in eq.~\eqref{eq:lag} conserve C.
When the pair is back to back about the photon axis, as it is in the collinear-target limit, the exchange maps
$\chi$ to $\chi+\pi$. The spin-summed $\cos\chi$ term of the $\tau^-$ azimuth then vanishes, whereas an ordering
that does not refer to the charge retains it. With $z_\mp=(k_u\cdot p_{1,2})/(k_u\cdot q)$, where $k_u$ is the momentum of the incoming
untagged beam lepton, let $\chi_<$ be the azimuth of the $\tau$ with the smaller $z_\mp$. In the collinear-target
limit this is the ordering by light-cone fraction used in the single-tag muon analyses~\cite{OPAL:1999rcd}.

\paragraph{Dipole couplings and the \texorpdfstring{$\tau$}{tau}-pair spin state}
We describe the coupling of the $\tau$ to the photon by the effective Lagrangian
\begin{equation}
\mathcal L=-eQ_\tau\bar\psi\gamma^\mu\psi A_\mu-\frac{eQ_\tau a_\tau}{4\mt}\bar\psi\sigma^{\mu\nu}\psi F_{\mu\nu}
-\frac i2d_\tau\bar\psi\sigma^{\mu\nu}\gamma_5\psi F_{\mu\nu},
\label{eq:lag}
\end{equation}
where $\psi$ is the $\tau$ field, $\mt$ its mass and $eQ_\tau$ its charge with $Q_\tau=-1$, $A_\mu$ is the photon
field with field strength $F_{\mu\nu}$, and $\sigma^{\mu\nu}=\frac i2[\gamma^\mu,\gamma^\nu]$. For an incoming
photon of momentum $q$ and polarization $\eps$, the vertex is $-ieQ_\tau\,\eps_\mu\Gamma^\mu(q)$ with
\begin{equation}
\Gamma^\mu(q)=\gamma^\mu+\frac{iF_2}{2\mt}\sigma^{\mu\nu}q_\nu+\frac{F_3}{2\mt}\sigma^{\mu\nu}q_\nu\gamma_5.
\label{eq:vertex}
\end{equation}
We take leading-order QED, corresponding to $F_2=F_3=0$, as our baseline and interpret the dipole as contributions beyond the SM. In particular, $F_2=a_\tau^{NP}$ denotes the new-physics contribution to the anomalous magnetic moment and $F_3=2\mt d_\tau/e$. An EDM of $d_\tau=10^{-17}\,e$\,cm thus corresponds to
$F_3=1.80\times10^{-3}$.

In the SM effective field theory, the dipole operators of eq.~\eqref{eq:lag} arise after electroweak symmetry
breaking from gauge-invariant dimension-six operators~\cite{Grzadkowski:2010es}. We insert the same constant $F_2$
and $F_3$ at both photon vertices and interpret them as the $a_\tau^{NP}$ and $d_\tau$ within this local model.
If the vertex depends on the photon virtuality or on the virtuality of the internal $\tau$ line, the measurement
instead constrains a weighted average of its values over the selected kinematics.

Hermiticity of eq.~\eqref{eq:lag} requires real coefficients, and $\mathrm{Re}\,F_2$ and $\mathrm{Re}\,F_3$ are
our primary dipole parameters. Although the incident photons are spacelike or nearly real, the full process can
acquire absorptive parts at higher orders, because the pair is produced above the $\tau^+\tau^-$ threshold and
intermediate states can go on shell. We represent such effects by imaginary insertions of $F_2$ and $F_3$.
 These insertions are phenomenological directions in coupling space rather than
coefficients of the Hermitian Lagrangian, and their size would follow from a higher-order calculation.

The normalized spin density matrix $\rho=R/\Tr R$ of the $\tau$ pair is written in the Fano form
\begin{equation}
\rho=\tfrac14\big[\mathbb{I} \otimes\mathbb{I}+\bm B_1\cdot\bm\sigma\otimes\mathbb{I}+\mathbb{I}\otimes\bm B_2\cdot\bm\sigma
+C_{ij}\,\sigma_i\otimes\sigma_j\big],
\label{eq:fano}
\end{equation}
where $\bm B_1$ and $\bm B_2$ are the single-spin vectors of the $\tau^-$ and the $\tau^+$ and $C_{ij}$ is
their $3\times3$ spin-correlation matrix. Both spins are quantized along the helicity axes of the $\tau^-$ in
the two-photon rest frame,
\begin{equation}
(x,y,z)=(\hat e_\theta,\hat e_\phi,\hat n),\qquad
\hat e_\phi=\frac{\hat z^*\times\hat n}{|\hat z^*\times\hat n|},\qquad
\hat e_\theta=\hat e_\phi\times\hat n,
\label{eq:axes}
\end{equation}
where $\hat n$ is the $\tau^-$ direction and $\hat z^*$ the direction of the photon emitted by the $e^-$ beam.
Each spin is measured in its $\tau$ rest frame, reached from the two-photon frame by a pure boost. The four spin
states of the $\tau$ pair are ordered as $(++,+-,-+,--)$, each sign denoting a spin projection on the common
$z$ axis, and appendix~\ref{app:amp} relates these states to the spinors used in the amplitudes. Because the axes
refer to the photon from the $e^-$ beam rather than to the tagged photon, the $e^-$ and $e^+$ tags share them,
and CP maps the two tag samples onto each other with $\bm B_1\leftrightarrow\bm B_2$ and $C\to C^T$
(appendix~\ref{app:cp}).

\paragraph{Quantum-information quantities}
For a selected sample we weight averages with the rate,
$\langle O\rangle=\int d\mu\,O\,\Tr R/\int d\mu\,\Tr R$ for any function $O$ of the production kinematics.
The measure $d\mu$ is the factor multiplying $\Tr R$ in eq.~\eqref{eq:xsec}, including the phase space
$d\Phi_4$, times the selection function of the sample, which section~\ref{sec:sim} specifies together with the
detector model, and $\int d\mu\,\Tr R$ is the selected cross section.
The corresponding fictitious state is
\begin{equation}
\bar\rho=\frac{\int d\mu\,R}{\int d\mu\,\Tr R},
\label{eq:rhobar}
\end{equation}
whose Fano coefficients $(\bar{\bm B}_1,\bar{\bm B}_2,\bar C)$ are the averages $\langle\bm B_1\rangle$,
$\langle\bm B_2\rangle$ and $\langle C\rangle$ of the event-level coefficients in the event-dependent axes of
eq.~\eqref{eq:axes}. 
We therefore evaluate the quantum-information  quantities on
$\bar\rho$. The concurrence~\cite{Wootters:1997id}
\begin{equation}
\mathcal C(\bar\rho)=\max(0,\lambda_1-\lambda_2-\lambda_3-\lambda_4),
\end{equation}
where the $\lambda_k$ are the square roots of the eigenvalues of
$\bar\rho(\sigma_y\otimes\sigma_y)\bar\rho^*(\sigma_y\otimes\sigma_y)$ in decreasing order, is nonzero if and
only if the two-qubit state is entangled. The Horodecki quantity $m_{12}$, defined as the sum of the two largest
eigenvalues of $\bar C^T\bar C$, determines the maximal expectation value of the Clauser-Horne-Shimony-Holt (CHSH)~\cite{Clauser:1969ny}, given by $2\sqrt{m_{12}}$~\cite{Horodecki:1995nsk}. The state can violate the CHSH inequality  if and only if $m_{12}>1$.

\section{Simulation and event selection}
\label{sec:sim}
In this section,  we describe the event generation, the detector model and the selection criteria for the four single-tag samples defined by the charge of the 
tagged lepton $e^{\pm}$ and the detector region endcap or barrel.

\paragraph{Generator.} We integrate eq.~\eqref{eq:xsec} with the Monte Carlo (MC) integrator
VEGAS~\cite{Lepage:1977sw}. Events are generated in the $\ee$ c.m.\ frame and boosted to the laboratory with the
SuperKEKB beam energies of 7.0~GeV ($e^-$) and 4.0~GeV ($e^+$) and the 83~mrad crossing angle. For orientation, the two-photon-fusion cross section without cuts is $\sigma(\ee\to\ee\tautau)=15.264\pm0.007$~pb.
At generation we require $Q^2>0.3$~GeV$^2$ for the tagged photon, below the smallest virtuality of  accepted
tag, and leave the virtuality $Q_u^2$ of the untagged photon free up to its kinematic limit, so that the
detector veto alone restricts the untagged side. We use $\mt=1.77686$~GeV~\cite{ParticleDataGroup:2022pth}.
\paragraph{The $\pi\pi$ decay channel.}
The decay analysis uses $\tau^-\to\pi^-\nu_\tau$ and $\tau^+\to\pi^+\bar\nu_\tau$ in the narrow-width
approximation and retains the full production spin density matrix~\cite{Tsai:1971vv}. Let $\hat n_-$ and
$\hat n_+$ be the pion directions in the respective $\tau$ rest frames. Both pions analyze the spin with unit analyzing power and opposite signs for the two
charges, so that the differential cross section factorizes as
\begin{equation}
d\sigma_{\pi\pi}=\mathcal B_\pi^2\,d\sigma\,
\frac{d\Omega_-\,d\Omega_+}{(4\pi)^2}\,
\Tr\!\left[\rho\,(\Sigma_-\otimes\Sigma_+)\right],
\qquad \Sigma_\mp=\mathbb I\pm\hat n_\mp\cdot\bm\sigma,
\label{eq:pipi_factorization}
\end{equation}
where $d\sigma$ is the production cross section, $\rho=R/\Tr R$, and
$\mathcal B_\pi=\mathrm{BR}(\tau^-\to\pi^-\nu_\tau)=0.1082$~\cite{ParticleDataGroup:2026mpi}. 
Pion directions are generated isotropically and
weighted with the spin factor of eq.~\eqref{eq:pipi_factorization}, so that integration over both solid angles
gives $\sigma_{\pi\pi}=\mathcal B_\pi^2\sigma$. Appendix~\ref{app:amp} derives this
normalization and the opposite signs of the two analyzers.

\paragraph{Detector and selection.} We model the detector response using the resolutions given in the Belle~II Technical Design
Report~\cite{Belle-II:2010dht} and the Belle~II Physics Book~\cite{Belle-II:2018jsg}. 
All selection criteria are applied in the laboratory frame.
The energy and angles of the tagged electron or positron are
smeared according to the electromagnetic calorimeter (ECL)
resolutions, $\sigma_E/E=0.2\%/E\oplus1.6\%/E^{1/4}\oplus1.2\%$
and $\sigma_\theta=\sigma_\phi=4\,\mathrm{mrad}/\sqrt{E}$, where $E$ is in GeV.
We require the tagged lepton to have $E>1.5$~GeV and define
four samples according to its charge and polar angle.
We select $e^-$ tags in the forward endcap
($12.4^\circ<\theta<31.4^\circ$), $e^+$ tags in the backward
endcap ($130.7^\circ<\theta<155.1^\circ$), and tags of either
charge in the barrel ($32.2^\circ<\theta<128.7^\circ$),
with the two barrel samples analyzed separately.
To ensure that the other scattered beam lepton remains undetected,
we veto events in which it has $E>0.5$~GeV within the ECL
acceptance ($12.4^\circ<\theta<155.1^\circ$) or
$p_T>0.1$~GeV within the tracking acceptance
($17^\circ<\theta<150^\circ$).

\paragraph{Tag frame.} In all numerical results, $\chi$ is defined in the \emph{tag frame}, the rest frame of the four-momentum
$q+k_u$ of the tagged photon and the incoming untagged beam lepton, with $\hat z$ along $q$ and $\hat x$ along the transverse momentum of the tag. This frame is
constructed from the measured tag and the beam momenta alone. When the target photon is collinear with
its beam, the tag frame and the two-photon rest frame differ by a boost along the photon axis, so that their
azimuths coincide. At finite target recoil the two azimuths can differ at $O(p_{T,u}/W)$, where $p_{T,u}$ is the transverse momentum of the untagged photon in tag frame, and the simulation uses the tag-frame
angle throughout. 

\section{Spin state and dipole responses at the $\tau$ level}
\label{sec:tau}
In this section, we analyze the four tag samples using the generated $\tau$ momenta.
We evaluate the production azimuth $\chi$ in the tag frame and express the spin components
in the common basis of eq.~\eqref{eq:axes}. In section~\ref{sec:taustate}, we examine how the SM production rate
and the $\tau$-pair spin correlations vary with $\chi$. In section~\ref{sec:dstruct}, we identify the spin--angular moments
that respond linearly to the dipole couplings.
These results determine the pion angular distributions studied in section~\ref{sec:pipi}.

\subsection{Standard Model rate, spin correlations and entanglement}
\label{sec:taustate}
\begin{figure}[!htbp]
\centering
\includegraphics[width=0.85\textwidth]{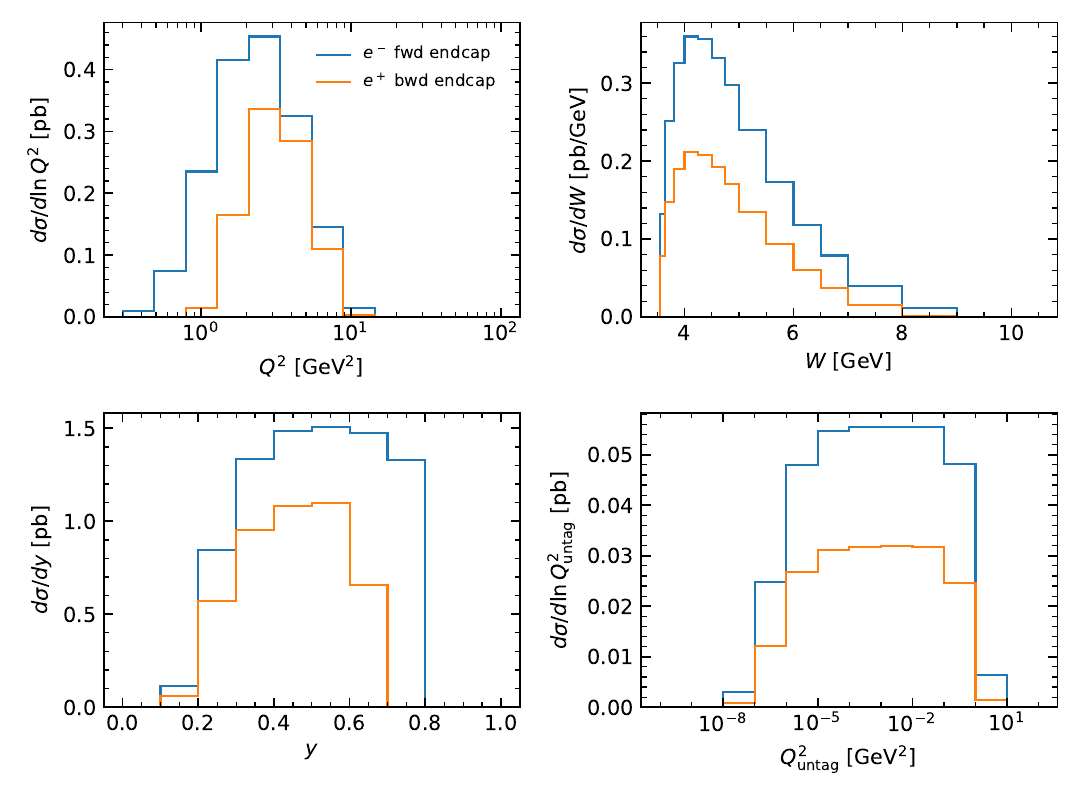}
\caption{SM distributions of the tagged-photon virtuality $Q^2$, the $\tau$-pair invariant mass $W$, the
energy fraction $y$ and the untagged-photon virtuality $Q_u^2$ for the two endcap tag samples.}
\label{fig:kin}
\end{figure}

The SM cross sections ($F_2=F_3=0$) for the four tag
samples are listed in table~\ref{tab:tag} and sum to $1.670$~pb.
The two endcap samples contribute $1.252$~pb at mean tagged-photon virtualities
$\langle Q^2\rangle=2.8$--$3.5$~GeV$^2$, whereas the barrel samples reach $\langle Q^2\rangle=13$--$14$~GeV$^2$.
In the endcap samples (figure~\ref{fig:kin}) the invariant mass of the $\tau$ pair peaks at $W=4$--$5$~GeV and
most events have $0.2\lesssim y\lesssim0.8$. The untagged photon is nearly real, with
$\langle Q_u^2\rangle=0.06$--$0.08$~GeV$^2$.

\begin{table}[!htbp]
\centering
\caption{SM single-tag $\ee\to\ee\tautau$ at the $\tau$ level after the tag selection and the
untagged-lepton veto. The azimuth $\chi$ refers to the $\tau^-$ and $\chi_<$ to the $\tau$ with the smaller
$z_\mp$, defined in section~\ref{sec:formalism}.
}
\label{tab:tag}
\begin{tabular}{lcccccc}
\toprule
tag & $\sigma$ [pb] & $\langle Q^2\rangle$ [GeV$^2$] & $\langle Q^2_u\rangle$ [GeV$^2$] & $\langle W\rangle$ [GeV] & $\langle\cos2\chi\rangle$ & $\langle\cos\chi_<\rangle$\\
\midrule
$e^-$ fwd endcap & 0.8095 & 2.80 & 0.083 & 5.07 & 0.0698 & 0.0183\\
$e^+$ bwd endcap & 0.4421 & 3.48 & 0.062 & 4.95 & 0.0770 & 0.0233\\
$e^-$ barrel     & 0.2225 & 13.2 & 0.081 & 5.39 & 0.0547 & 0.0320\\
$e^+$ barrel     & 0.1959 & 14.4 & 0.064 & 5.31 & 0.0583 & 0.0361\\
\midrule
sum              & 1.670  &      &       &      &        & \\
\bottomrule
\end{tabular}
\end{table}

\begin{figure}[!htbp]
\centering
\includegraphics[width=0.65\textwidth]{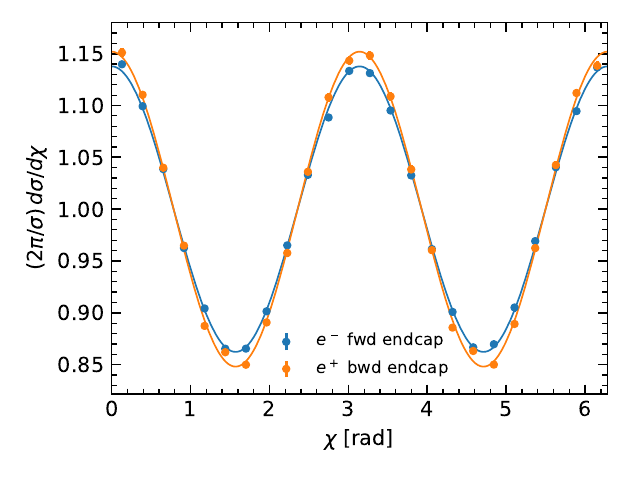}
\caption{Normalized $\tau^-$ azimuthal distributions in the tag frame for the two endcap samples.}
\label{fig:chi}
\end{figure}

The rate depends on $\chi$ mainly through the second harmonic, which arises from the T--T interference. 
Its Fourier coefficient $2\langle\cos2\chi\rangle$ ranges from $0.109$ to $0.154$ across the
four tags and equals $0.140$ for the $e^-$ forward tag, a modulation of about $\pm14\%$ about the azimuthal
mean. Keeping only this harmonic, the normalized distribution is
\begin{equation}
\frac{2\pi}{\sigma}\frac{d\sigma}{d\chi}
= 1+2\langle\cos2\chi\rangle\cos2\chi.
\label{eq:sm_rate_chi}
\end{equation}
The positive coefficient enhances production near the tag plane ($\chi=0,\pi$) and suppresses it
perpendicular to the plane ($\chi=\pi/2,3\pi/2$), and figure~\ref{fig:chi} shows that this form describes the
endcap distributions well. The other harmonics are much smaller, in accordance with the symmetries of
section~\ref{sec:formalism}. The sine moment $|\langle\sin2\chi\rangle|\lesssim 10^{-4}$ is consistent with
the vanishing sine terms of a reflection-symmetric rate, and the first harmonic of the $\tau^-$ azimuth,
$|\langle\cos\chi\rangle|<10^{-3}$, is suppressed by the $\tau^-\leftrightarrow\tau^+$ exchange. The
ordering by $z_\mp$, which does not refer to the charge, retains the T--L term with
$\langle\cos\chi_<\rangle=0.018$--$0.036$.

The spin correlations depend on $\chi$ more strongly than the rate. Let $\bar C_{ij}(\chi)$ denote the
correlation matrix at fixed $\chi$, integrated over the other selected kinematics, with the
rate-weighted Fourier coefficients
\begin{equation}
2\langle C_{ij}h(\chi)\rangle
=\frac{2}{\sigma}\int_0^{2\pi}d\chi\,
\frac{d\sigma}{d\chi}\,\bar C_{ij}(\chi)h(\chi),
\qquad h\in\{\cos2\chi,\sin2\chi\}.
\label{eq:sm_spin_moments}
\end{equation}
For the $e^-$ forward tag, representative values are
\begin{align}
2\langle C_{xz}\cos2\chi\rangle&=-0.369,&
2\langle C_{zx}\cos2\chi\rangle&=+0.365,\nonumber\\
2\langle C_{xy}\sin2\chi\rangle&=+0.210,&
2\langle C_{yz}\sin2\chi\rangle&=+0.217.
\label{eq:sm_spin_values}
\end{align}
These magnitudes of these coefficients exceed the rate coefficient $2\langle\cos2\chi\rangle=0.140$ by factors of 1.5--2.6. The
$\cos2\chi$ coefficients of $C_{xz}$ and $C_{zx}$ are nearly opposite, so that this modulation resides in the
antisymmetric part of the correlation matrix, a pattern that the $\tau^-\leftrightarrow\tau^+$ exchange imposes.
 The sine coefficients are sizeable although the sine moments of the rate vanish.
Under the reflection in the tag plane the spin components along $\hat e_\theta$ and $\hat n$ change sign whereas
the one along $\hat e_\phi$ does not, so that correlations with a single index along $\hat e_\phi$, such as
$C_{xy}$ and $C_{yz}$, are odd under the reflection and pair with $\sin2\chi$.

\begin{figure}[!htbp]
\centering
\includegraphics[width=0.95\textwidth]{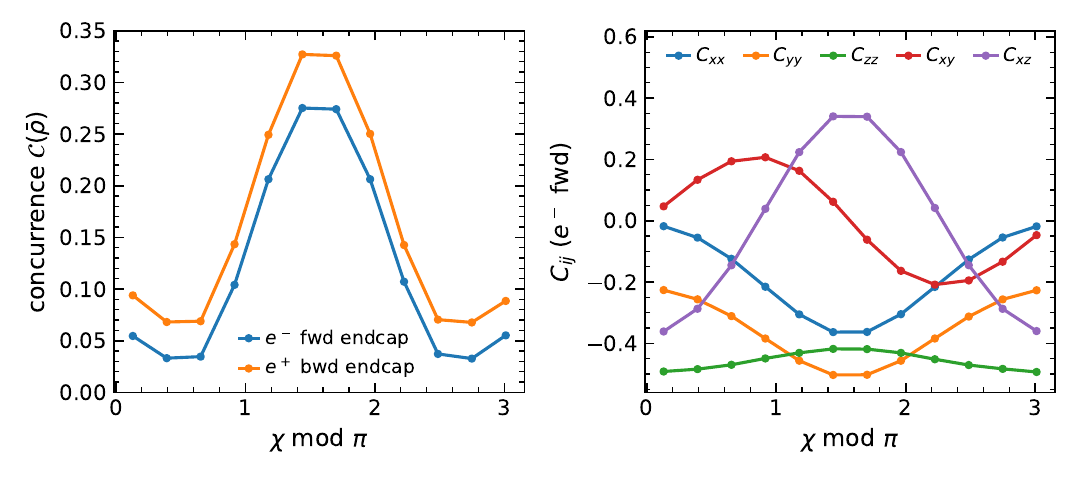}
\caption{SM spin state in $15^\circ$ bins of $\chi\bmod\pi$. Left: concurrence of the density matrix averaged
within each bin, for the two endcap tags. Right: selected entries of the bin-averaged correlation matrix for
the $e^-$ forward tag.
}
\label{fig:statechi}
\end{figure}

Figure~\ref{fig:statechi} shows the resulting variation of the spin structure. For the $e^-$ forward tag,
$\bar C_{xz}$ is about $-0.36$ in the $15^\circ$ bins next to the tag plane and $+0.34$ in those next to
$\chi=\pi/2$, while $\bar C_{xy}$ reverses sign across $\chi=\pi/2$. These correlations largely cancel in the
$\chi$-integrated state, and the production azimuth recovers them, which motivates combining the tag azimuth
with the spin-sensitive decay observables.

Because the correlations vary with $\chi$, an azimuthal selection also changes the entanglement of the
ensemble. Table~\ref{tab:quad} lists the concurrence and $m_{12}$ of $\bar\rho$ for inclusive, azimuth-selected
and near-threshold samples. The inclusive $e^-$ forward sample has vanishing concurrence at the quoted
precision, whereas the intervals $\chi\bmod\pi\in[0,\pi/4)$ and $[\pi/4,\pi/2)$ give $\mathcal C=0.025$ and
$0.174$, respectively. The $e^+$ backward tag gives $0.060$ and $0.216$ in the same intervals, compared with
$0.024$ for its inclusive sample. The concurrence thus increases towards $\chi=\pi/2$, where the rate is lowest,
and reaches $\mathcal C=0.28$ and $0.33$ for the two endcap tags in the narrower bins of
figure~\ref{fig:statechi} adjacent to $\pi/2$. The barrel samples vary less, with $0.076$ and $0.073$ in the two
intervals for the $e^-$ tag and $0.102$ and $0.098$ for the $e^+$ tag. In every case the inclusive concurrence
lies below the rate-weighted average of the interval values. The concurrence is convex, so that its value on
the averaged density matrix cannot exceed the average of its values on the components, and mixing intervals
with different spin structures lowers it.

\begin{table}[!htbp]
\centering
\caption{Concurrence and Horodecki quantity of the SM state $\bar\rho$ for inclusive,
azimuth-selected and near-threshold samples. ``Inclusive'' denotes the tag selection and the veto without
further cuts. The angular intervals refer to $\chi\bmod\pi$, and the reflected intervals $[3\pi/4,\pi)$ and
$[\pi/2,3\pi/4)$ give values compatible with $[0,\pi/4)$ and $[\pi/4,\pi/2)$, respectively. The
$W<3.8$~GeV rows are integrated over $\chi$.}
\label{tab:quad}
\begin{tabular}{llccc}
\toprule
tag & selection & $\sigma$ [pb] & $\mathcal C(\bar\rho)$ & $m_{12}(\bar\rho)$\\
\midrule
$e^-$ fwd & inclusive             & 0.8095 & 0.000 & 0.337\\
          & $\chi\in[0,\pi/4)$     & 0.2204 & 0.025 & 0.476\\
          & $\chi\in[\pi/4,\pi/2)$ & 0.1843 & 0.174 & 0.492\\
          & $W<3.8$ GeV            & 0.0505 & 0.732 & 1.423\\
\midrule
$e^+$ bwd & inclusive             & 0.4421 & 0.024 & 0.356\\
          & $\chi\in[0,\pi/4)$     & 0.1216 & 0.060 & 0.520\\
          & $\chi\in[\pi/4,\pi/2)$ & 0.0997 & 0.216 & 0.561\\
          & $W<3.8$ GeV            & 0.0296 & 0.738 & 1.422\\
\midrule
$e^-$ barrel & inclusive          & 0.2225 & 0.038 & 0.313\\
             & $W<3.8$ GeV        & 0.0088 & 0.806 & 1.570\\
$e^+$ barrel & inclusive          & 0.1959 & 0.062 & 0.335\\
             & $W<3.8$ GeV        & 0.0082 & 0.807 & 1.577\\
\bottomrule
\end{tabular}
\end{table}

\begin{figure}[!htbp]
\centering
\includegraphics[width=0.65\textwidth]{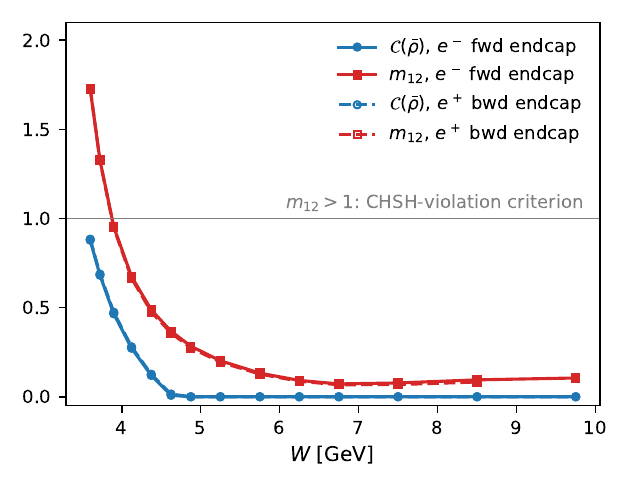}
\caption{Concurrence and Horodecki $m_{12}$ of the SM ensemble in each $W$ bin, integrated over
$\chi$. Solid lines with filled symbols show the $e^-$ forward tag and dashed lines with open symbols the
$e^+$ backward tag. The horizontal line marks the CHSH-violation threshold $m_{12}=1$, which the first two
mass bins exceed.}
\label{fig:stateW}
\end{figure}

Selecting low invariant masses strengthens the correlations further. For $W<3.8$~GeV the $e^-$ forward
sample has $(\bar C_{xx},\bar C_{yy},\bar C_{zz})=(-0.777,-0.797,-0.886)$, close to the values $(-1,-1,-1)$ of
the spin singlet. Near threshold the pair is produced in the S wave, and because the photon pair is C even, it
forms the spin singlet ${}^1S_0$, in line with the near-threshold entanglement found for quasi-real
photons. Across the four tags this selection gives $\mathcal C=0.73$--$0.81$ and
$m_{12}=1.42$--$1.58$, and thus satisfies the CHSH-violation criterion $m_{12}>1$ in every sample, while
retaining about $6$--$7\%$ of each endcap sample. Figure~\ref{fig:stateW} shows the mass dependence for the
two endcap tags. The quantity $m_{12}$ reaches about $1.73$ in the first bin, stays above unity up to
$3.8$~GeV and falls to $0.95$ in the $3.8$--$4.0$~GeV bin, and the concurrence vanishes at the quoted precision
from the bin starting at $4.75$~GeV upwards.

One antisymmetric correlation survives the integration over $\chi$ already in the SM. For the inclusive
endcap samples,
\begin{equation}
\tfrac12\big(\bar C_{xz}-\bar C_{zx}\big)=
\begin{cases}-0.0563 & (e^-\ \text{forward}),\\ +0.0715 & (e^+\ \text{backward}).\end{cases}
\label{eq:sm_antisym}
\end{equation}
With the spin operators $\bm s_1=\bm\sigma\otimes\mathbb I$ and $\bm s_2=\mathbb I\otimes\bm\sigma$, this
combination enters eq.~\eqref{eq:fano} as
$\tfrac12(\bar C_{xz}-\bar C_{zx})(s_{1x}s_{2z}-s_{1z}s_{2x})=-\tfrac12(\bar C_{xz}-\bar C_{zx})\,
(\bm s_1\times\bm s_2)\cdot\hat e_\phi$, the component of $\bm s_1\times\bm s_2$ normal to the production
plane. Its sign follows the tag charge, as CP conservation requires: CP exchanges the tag charges and maps
$C\to C^T$ (appendix~\ref{app:cp}), so that the antisymmetric part has opposite signs in CP-image samples. The
forward and backward endcap acceptances of Belle~II are not CP images of each other, and the two values in
eq.~\eqref{eq:sm_antisym} therefore sum to $0.0152$ rather than to zero. With the common c.m.\ selection of
appendix~\ref{app:cp} they become $-0.083$ and $+0.083$, and the averaged matrices obey the transposition
relation within the MC uncertainties. A CP null test built from the two tags therefore requires matched
acceptances or an acceptance correction. With the SM spin state established, we now turn to its linear
response to the dipole couplings.

\subsection{Response of the spin state to the dipole couplings}
\label{sec:dstruct}
We now identify which components of the spin state carry the dipole interference and how that interference
depends on the tagged-photon polarization. To this end we choose angular moments adapted to the spin
decomposition of eq.~\eqref{eq:fano} and to the photon-helicity interference of eq.~\eqref{eq:sf}, and
calculate their linear responses to the four couplings
$g_a\in\{\mathrm{Re}\,F_2,\mathrm{Im}\,F_2,\mathrm{Re}\,F_3,\mathrm{Im}\,F_3\}$, collected in the vector $\bm g$.

\paragraph{Spin--angular moments.}
The 16 Fano operators
\begin{equation}
f\in\{\mathbb I\otimes\mathbb I,\ \sigma_i\otimes\mathbb I,\
\mathbb I\otimes\sigma_j,\ \sigma_i\otimes\sigma_j\},\qquad i,j\in\{x,y,z\},
\label{eq:moment_spin_basis}
\end{equation}
with $\Tr(ff')=4\delta_{ff'}$, form a complete orthogonal basis of Hermitian operators in the two-spin space
and project onto the rate, the two single-spin vectors and the correlation matrix, respectively. Here and
below, a Fano label such as $C_{xy}$ or $B_{1y}$ in a subscript denotes the associated operator,
$\sigma_x\otimes\sigma_y$ or $\sigma_y\otimes\mathbb I$. 
For the angular dependence, the helicity
differences $a-a'\in\{0,\pm1,\pm2\}$ of the tagged-photon density matrix, visible in the phases of
eq.~\eqref{eq:rho}, select the five functions
\begin{equation}
h(\chi)\in\{1,\cos\chi,\sin\chi,\cos2\chi,\sin2\chi\},
\label{eq:moment_angular_basis}
\end{equation}
whose first harmonics resolve the T--L and second harmonics the T--T interference. Each pair $(f,h)$ defines
the observable
\begin{equation}
\widehat{\mathcal O}_{f,h}(\Phi)=f\,h[\chi(\Phi)],
\end{equation}
where $\Phi$ denotes the production kinematics, including the variables needed to implement the tag
measurement. We keep all five harmonics, since recoil,
acceptance and resolution can mix angular structures.

The corresponding normalized moments are
\begin{equation}
M_{f,h}(\bm g)=\frac{1}{\sigma(\bm g)}
\int d\mu\,\Tr\!\left[R(\Phi;\bm g)\widehat{\mathcal O}_{f,h}(\Phi)\right],\qquad
\sigma(\bm g)=\int d\mu\,\Tr R(\Phi;\bm g),
\label{eq:spin_angular_moment}
\end{equation}
where $d\mu$ is the measure used eq.~\eqref{eq:rhobar}, so that $\sigma(\bm g)$ is the selected cross
section. Since neither $d\mu$ nor the weights depend on the couplings, the couplings enter only through $R$. 
We have
$M_{\mathbb I\otimes\mathbb I,h}=\langle h\rangle$, $M_{\sigma_i\otimes\mathbb I,h}=\langle B_{1i}h\rangle$ and
$M_{\sigma_i\otimes\sigma_j,h}=\langle C_{ij}h\rangle$. For $h=1$ these are the Fano coefficients of
$\bar\rho$, while for $h\ne1$ they retain angular correlations that can cancel in $\bar\rho$,
such as those of eq.~\eqref{eq:sm_spin_values}. Since $\int_0^{2\pi}d\chi\,h^2/(2\pi)=1/2$ for each
nonconstant harmonic, $2M_{f,h}$ is the Fourier coefficient of the rate-weighted spin distribution. The spin
trace in eq.~\eqref{eq:spin_angular_moment} is an ensemble expectation value, measured through decay angular
weights, which section~\ref{sec:dict} gives for the $\pi\pi$ channel.

\paragraph{Linear dipole responses.}
To first order in the couplings, the production matrix is
\begin{equation}
R(\Phi;\bm g)=R_0(\Phi)+\sum_a g_aR_a(\Phi)+O(g^2),\qquad
R_a=\left.\frac{\partial R}{\partial g_a}\right|_0,
\label{eq:moment_linear_R}
\end{equation}
where $R_a$ is the interference of the dipole amplitude with the SM amplitude. We define the interference
projections
\begin{equation}
\Dr^{(a)}_{f,h}=\frac{1}{\sigma_0}\int d\mu\,\Tr(R_a f)h(\chi),
\label{eq:dipole_response}
\end{equation}
where $\sigma_0=\sigma(\bm0)$ is the SM cross section. The $16\times5$ choices give 80 projections per coupling,
five for the rate and 75 for the spin. The constant rate projection $\Dr^{(a)}_{\mathbb I\otimes\mathbb I,1}$ is
the relative change of the total rate, which is measured through the event yield, whereas the normalized moment
$M_{\mathbb I\otimes\mathbb I,1}=1$ is fixed by construction.
Differentiating eq.~\eqref{eq:spin_angular_moment} gives the slopes of the normalized moments,
\begin{equation}
K^{(a)}_{f,h}\equiv\left.\frac{\partial M_{f,h}}{\partial g_a}\right|_0
=\Dr^{(a)}_{f,h}-M^{(0)}_{f,h}\Dr^{(a)}_{\mathbb I\otimes\mathbb I,1},\qquad
\left.\frac{\partial\ln\sigma}{\partial g_a}\right|_0
=\Dr^{(a)}_{\mathbb I\otimes\mathbb I,1},
\label{eq:dipole_normalized}
\end{equation}
so that $M_{f,h}(\bm g)=M^{(0)}_{f,h}+\sum_a g_aK^{(a)}_{f,h}+O(g^2)$, with $M^{(0)}_{f,h}$ the SM moment. A
normalized moment thus responds to a coupling through the part of its interference projection that differs from
the normalization term $M^{(0)}_{f,h}\Dr^{(a)}_{\mathbb I\otimes\mathbb I,1}$, and we compute both terms from the
same events. The projections $\Dr$ are the slopes of the moments normalized to the SM cross section, the $K$ are
those of the normalized moments, and neither includes the Fourier factor of two used in
eq.~\eqref{eq:sm_spin_moments}. The 80 projections are statistically correlated and serve here to expose the
physical origin of each response. The following section estimates the statistical reach of two of them in
the $\pi\pi$ channel.

\paragraph{Selection rules.}
Tables~\ref{tab:dstruct}--\ref{tab:dstruct_im} list the coefficients for the $e^-$ forward tag, with one table
each for $\mathrm{Re}\,F_2$, $\mathrm{Re}\,F_3$ and the two imaginary insertions. Besides the rate and the
diagonal correlations, we use the combinations
\begin{equation}
B_{\pm i}=B_{1i}\pm B_{2i},\qquad S_{ij}=C_{ij}+C_{ji},\qquad A_{ij}=C_{ij}-C_{ji}\qquad(ij=xy,xz,yz),
\label{eq:dipole_combinations}
\end{equation}
and in subscripts these labels denote the corresponding combinations of Fano operators. The combinations are even or odd
 under the $\tau^-\leftrightarrow\tau^+$ exchange, which reverses
$\hat e_\phi$ and $\hat n$, leaves $\hat e_\theta$ unchanged and maps $\chi$ to $\chi+\pi$, so that a harmonic
of order $n$ acquires the sign $(-1)^n$. The rate, the diagonal correlations, $A_{xy}$, $A_{xz}$, $S_{yz}$,
$B_{+x}$, $B_{-y}$ and $B_{-z}$ are even under the exchange and therefore respond in the harmonics $1$,
$\cos2\chi$ and $\sin2\chi$, whereas $S_{xy}$, $S_{xz}$, $A_{yz}$, $B_{-x}$, $B_{+y}$ and $B_{+z}$ are odd and
respond in $\cos\chi$ and $\sin\chi$. This rule is exact when the $\tau$ pair is back to back about the
tag-frame axis, and the transverse recoil of the untagged photon keeps the
forbidden entries below $0.02$ in all four tag samples.

A second rule, which follows from P and naive time reversal $T_N$, determines which couplings
can populate a moment. P reverses all momenta and leaves the spins unchanged, whereas $T_N$ reverses all momenta
and spins without interchanging the initial and final states. Each operation, followed by a rotation by $\pi$
about the normal to the tag plane, reflects all momenta in that plane. This reflection maps $\chi$ to $-\chi$
and leaves the selection unchanged up to small effects of the beam crossing angle, so that the sine harmonics are
odd and the cosine harmonics even under both operations. The spin components along $\hat e_\theta$ and $\hat n$
are odd under P and the one along $\hat e_\phi$ is even. Since $T_N$ in addition reverses each spin, these
assignments are interchanged under $T_N$. Rate and correlation moments, which contain no spin or two spins,
therefore behave in the same way under P and $T_N$, whereas single-spin moments behave in opposite ways.

The dynamics then decides which moments each coupling can reach. The QED vertex and the magnetic coupling
conserve P and the electric coupling violates it, so that at linear order $F_2$ populates only P-even and $F_3$
only P-odd moments. In the absence of absorptive parts, as at tree level, a
T-conserving interaction populates only $T_N$-even moments and the T-violating $\mathrm{Re}\,F_3$ only $T_N$-odd
ones. An absorptive insertion reverses this behaviour under $T_N$, so that $\mathrm{Im}\,F_2$ populates
$T_N$-odd and $\mathrm{Im}\,F_3$ populates $T_N$-even moments. Combining the two statements, the real couplings
change only the rate and the correlations, $\mathrm{Re}\,F_2$ through moments even under both operations and
$\mathrm{Re}\,F_3$ through moments odd under both, whereas the imaginary insertions change only the single-spin terms, $\mathrm{Im}\,F_2$ through P-even and $\mathrm{Im}\,F_3$ through P-odd moments. The SM conserves P
and T and has no absorptive parts at this order, so that the single-spin vectors of both $\tau$ leptons vanish. All entries
forbidden by this rule are below $3\times10^{-3}$ in the four tag samples. The electric couplings thus mirror the
real and imaginary parts of the EDM form factor in $\ee\to\tautau$, which generate CP-odd spin correlations and
a CP-odd asymmetry of the $\tau^+$ and $\tau^-$ single-spin vectors, respectively.

Together the two rules leave one or two harmonics for each row and coupling, and every entry shown in
tables~\ref{tab:dstruct}--\ref{tab:dstruct_im} lies in one of them. Under CP (appendix~\ref{app:cp}), $\bm B_+$
and $S$ are even, whereas $\bm B_-$ and $A$ are odd. All shifts quoted below are linear in one coupling, with the
others set to zero.

\begin{table}[t]
\centering
\small
\caption{Response to the real magnetic coupling for the $e^-$ forward tag at the $\tau$ level: interference
projections $\Dr^{(\mathrm{Re}\,F_2)}$ of eq.~\eqref{eq:dipole_response} and normalized-moment slopes
$K^{(\mathrm{Re}\,F_2)}$ of eq.~\eqref{eq:dipole_normalized}. The rows are the rate, the diagonal correlations and the combinations $S_{ij}$ and $A_{ij}$. Here and in
tables~\ref{tab:dstruct_ref3} and~\ref{tab:dstruct_im}, blanks denote magnitudes below $0.05$, and no factor of
two is included for $h\ne1$.}
\label{tab:dstruct}
\setlength{\tabcolsep}{4.5pt}
\begin{tabular}{lrrrrr@{\hspace{1.6em}}rrrrr}
\toprule
 & \multicolumn{5}{c}{$\Dr^{(\mathrm{Re}\,F_2)}$} & \multicolumn{5}{c}{$K^{(\mathrm{Re}\,F_2)}$}\\
\cmidrule(lr){2-6}\cmidrule(lr){7-11}
 & $1$ & $\cos\chi$ & $\sin\chi$ & $\cos2\chi$ & $\sin2\chi$ & $1$ & $\cos\chi$ & $\sin\chi$ & $\cos2\chi$ & $\sin2\chi$\\
\midrule
rate & $2.80$ &  &  &  &  &  &  &  & $-0.20$ & \\
$C_{xx}$ & $-2.42$ &  &  & $0.09$ &  & $-1.95$ &  &  & $-0.12$ & \\
$C_{yy}$ & $-2.72$ &  &  &  &  & $-1.75$ &  &  & $-0.18$ & \\
$C_{zz}$ & $-1.67$ &  &  &  &  & $-0.38$ &  &  & $0.11$ & \\
$S_{xy}$ &  &  & $0.23$ &  &  &  &  & $-0.11$ &  & \\
$A_{xy}$ &  &  &  &  & $0.97$ &  &  &  &  & $0.38$\\
$S_{xz}$ &  & $-0.22$ &  &  &  &  & $0.27$ &  &  & \\
$A_{xz}$ & $-0.39$ &  &  & $-1.35$ &  & $-0.08$ &  &  & $-0.33$ & \\
$S_{yz}$ &  &  &  &  & $-0.20$ &  &  &  &  & $-0.79$\\
$A_{yz}$ &  &  & $0.83$ &  &  &  &  & $0.25$ &  & \\
\bottomrule
\end{tabular}
\end{table}

\emph{Real magnetic coupling.} The coupling $\mathrm{Re}\,F_2$ changes both the rate and the shape of the spin
distributions. Table~\ref{tab:dstruct} lists the interference projections $\Dr$ and the normalized moment slopes $K$. The inclusive rate rises with
$\partial\ln\sigma/\partial\mathrm{Re}\,F_2=2.80$, and the normalized correlations $\bar C_{xx}$, $\bar C_{yy}$
and $\bar C_{zz}$ have slopes of approximately $-1.95$, $-1.75$ and $-0.38$. The Fourier coefficient $2\langle\cos2\chi\rangle$
of the rate has the slope $-0.40$, twice the table entry $-0.20$, which carries no Fourier factor. It changes
mainly through the normalization, since the $\cos2\chi$ interference projection of the rate is small. The normalization
subtraction in eq.~\eqref{eq:dipole_normalized} matters equally for the spin harmonics, because a spin moment
can have a sizeable SM value even when the corresponding rate moment vanishes. For example,
$\langle\cos\chi\rangle$ vanishes, but $\langle S_{xz}\cos\chi\rangle_0=-0.175$, so that
\begin{equation}
\left.\frac{\partial\langle S_{xz}\cos\chi\rangle}{\partial\mathrm{Re}\,F_2}\right|_0
= -0.217-(-0.175)\times2.80=+0.27.
\label{eq:dipole_subtraction_example}
\end{equation}
Similarly, $\langle A_{yz}\sin\chi\rangle_0\simeq0.207$ reduces the interference projection $0.826$ to a slope of
about $0.25$. These shape changes constrain $\mathrm{Re}\,F_2$ also when the overall normalization floats.

\emph{Real electric coupling.} The $\chi$-integrated rate and $\cos\chi$ and $\cos2\chi$ moments 
 are even under both P and $T_N$ and receive no linear contribution from $\mathrm{Re}\,F_3$. 
 The $\sin\chi$ and $\sin2\chi$ rate projections are allowed by these symmetries but remain
below $10^{-3}$ in magnitude for all four tags. Since the integrated rate is unchanged, the interference
projections in table~\ref{tab:dstruct_ref3} are also the slopes of the normalized moments. 
The real electric coupling leaves the single-spin vectors
unchanged, and the table therefore lists only the correlations.
 The leading $\chi$-integrated effect is an antisymmetric transverse correlation, which is absent in the SM,
\begin{equation}
\bar A_{xy}=\bar C_{xy}-\bar C_{yx}=-3.70\,\mathrm{Re}\,F_3,
\label{eq:dipole_edm_spin}
\end{equation}
which is a P- and
$T_N$-odd triple product of the two spins and the $\tau$ direction $(\bm s_1\times\bm s_2)\cdot\hat n$.
Resolving $\chi$ adds further responses, the
largest being $\Dr^{(\mathrm{Re}\,F_3)}_{A_{xz},\sin2\chi}\simeq-1.03$. The $\cos2\chi$ moment of $A_{xy}$, the
$\cos\chi$ moment of $A_{yz}$ and the $\cos2\chi$ moment of $S_{yz}$ follow with magnitudes of $0.35$--$0.39$,
and the $\sin2\chi$ moments of the diagonal correlations are smaller. Each of these moments is P and $T_N$ odd as
a whole, through the harmonic for $A_{xz}\sin2\chi$ and through the spin factor for $A_{xy}\cos2\chi$.

\begin{table}[t]
\centering
\small
\caption{Interference projections for the real electric coupling, for the $e^-$ forward tag at the $\tau$ level,
with the conventions of table~\ref{tab:dstruct}. 
}
\label{tab:dstruct_ref3}
\begin{tabular}{lrrrrr}
\toprule
 & \multicolumn{5}{c}{$\Dr^{(\mathrm{Re}\,F_3)}$}\\
\cmidrule(lr){2-6}
 & $1$ & $\cos\chi$ & $\sin\chi$ & $\cos2\chi$ & $\sin2\chi$\\
\midrule
$C_{xx}$ &  &  &  &  & $-0.20$\\
$C_{yy}$ &  &  &  &  & $-0.27$\\
$C_{zz}$ &  &  &  &  & $-0.07$\\
$S_{xy}$ &  &  &  &  & \\
$A_{xy}$ & $-3.70$ &  &  & $-0.39$ & \\
$S_{xz}$ &  &  & $0.16$ &  & \\
$A_{xz}$ &  &  &  &  & $-1.03$\\
$S_{yz}$ & $0.05$ &  &  & $0.35$ & \\
$A_{yz}$ &  & $-0.37$ &  &  & \\
\bottomrule
\end{tabular}
\end{table}

\emph{Imaginary insertions.} The absorptive insertions change only the single-spin vectors, shown in
table~\ref{tab:dstruct_im}, and their $\chi$-integrated signatures differ:
\begin{equation}
\bar B_{-y}=-0.17\,\mathrm{Im}\,F_2,\qquad
\bar B_{-z}=1.20\,\mathrm{Im}\,F_3.
\label{eq:dipole_im_spin}
\end{equation}
The $\mathrm{Im}\,F_2$ insertion gives each $\tau$ a single-spin vector along the normal direction.
For the $\tau^+$ this normal
is $-\hat e_\phi$, so that the two components on the common $y$ axis are opposite and only their difference
$B_{-y}$ is populated. Likewise, the $\mathrm{Im}\,F_3$ insertion gives both $\tau$ leptons single-spin vectors along their own
directions with the same sign, which on the common $z$ axis appears as the difference $B_{-z}$, accompanied by a
smaller in-plane sum $\bar B_{+x}\simeq-0.12\,\mathrm{Im}\,F_3$. Resolving $\chi$ adds further structure:
$B_{-y}$ also responds to $\mathrm{Im}\,F_2$ through $\cos2\chi$ ($-0.62$) and to $\mathrm{Im}\,F_3$ through
$\sin2\chi$ ($-1.03$).

\begin{table}[t]
\centering
\small
\caption{Interference projections of the single-spin combinations $B_{\pm i}$ for the imaginary insertions, for
the $e^-$ forward tag at the $\tau$ level, with the conventions of table~\ref{tab:dstruct}. 
}
\label{tab:dstruct_im}
\setlength{\tabcolsep}{4.5pt}
\begin{tabular}{lrrrrr@{\hspace{1.6em}}rrrrr}
\toprule
 & \multicolumn{5}{c}{$\Dr^{(\mathrm{Im}\,F_2)}$} & \multicolumn{5}{c}{$\Dr^{(\mathrm{Im}\,F_3)}$}\\
\cmidrule(lr){2-6}\cmidrule(lr){7-11}
 & $1$ & $\cos\chi$ & $\sin\chi$ & $\cos2\chi$ & $\sin2\chi$ & $1$ & $\cos\chi$ & $\sin\chi$ & $\cos2\chi$ & $\sin2\chi$\\
\midrule
$B_{+x}$ &  &  &  &  & $0.62$ & $-0.12$ &  &  & $-0.35$ & \\
$B_{-x}$ &  &  & $-0.22$ &  &  &  & $0.56$ &  &  & \\
$B_{+y}$ &  & $0.36$ &  &  &  &  &  & $0.14$ &  & \\
$B_{-y}$ & $-0.17$ &  &  & $-0.62$ &  &  &  &  &  & $-1.03$\\
$B_{+z}$ &  &  & $0.08$ &  &  &  & $-0.08$ &  &  & \\
$B_{-z}$ &  &  &  &  & $-0.16$ & $1.20$ &  &  & $0.39$ & \\
\bottomrule
\end{tabular}
\end{table}

\paragraph{Tag dependence.}
The other tag samples show the same structure, and appendix~\ref{app:dstruct_tags} gives their response tables.
For the $e^+$ backward tag, $\partial\ln\sigma/\partial\mathrm{Re}\,F_2=2.83$,
$\bar A_{xy}=-3.67\,\mathrm{Re}\,F_3$ and $\bar B_{-z}=1.20\,\mathrm{Im}\,F_3$, and the barrel tags
give $2.86$--$2.88$, approximately $-4.0$ and $1.12$--$1.13$ for the same coefficients. The normal single-spin component
depends more strongly on the acceptance: the coefficient of $\mathrm{Im}\,F_2$ in $\bar B_{-y}$ is $-0.17$,
$+0.22$, $-0.65$ and $+0.71$ for the $e^-$ forward, $e^+$ backward, $e^-$ barrel and $e^+$ barrel tags. 

The dipole couplings thus leave distinct imprints on the spin state. The real magnetic coupling changes the rate
and the correlations, the real electric coupling generates the antisymmetric transverse correlation of
eq.~\eqref{eq:dipole_edm_spin}, and the imaginary insertions give the two $\tau$ leptons single-spin vectors of equal sign
along their own production-plane normals ($\mathrm{Im}\,F_2$) or their own directions ($\mathrm{Im}\,F_3$), each
with its own azimuthal dependence.

\section{Spin observables in the \texorpdfstring{$\pi\pi$}{pi pi} decay channel}
\label{sec:pipi}
In section~\ref{sec:dict},  we express the pion angular distribution and the distributions of two observables. The slope of the opening-angle distribution measures $\mathrm{tr}\,\bar C$, provides an entanglement witness and probes $\mathrm{Re}\,F_2$. A triple product of the two pion directions and the $\tau^-$ direction probes $\mathrm{Re}\,F_3$ through the antisymmetric transverse correlation. Section~\ref{sec:reach} estimates the statistical sensitivity to the two couplings.

\subsection{Pion angular distribution 
}
\label{sec:dict} 

We average eq.~\eqref{eq:pipi_factorization} over the selected production kinematics and expand the spin trace in terms of the Fano coefficients $(\bar{\bm B}_1,\bar{\bm B}_2,\bar C)$ to obtain the normalized distribution

\begin{equation}
\frac{1}{N}\frac{dN}{d\Omega_-\,d\Omega_+}
=\frac{1}{(4\pi)^2}
\left[1+\bar{\bm B}_1\cdot\hat n_--\bar{\bm B}_2\cdot\hat n_+
-\hat n_{-,i}\bar C_{ij}\hat n_{+,j}\right].
\label{eq:pipi}
\end{equation}
Since both spins and both pion directions are referred to the common axes, the two single-pion terms carry the
opposite signs of the analyzing powers. With $\int d\Omega\,\hat n_i/(4\pi)=0$ and $\int d\Omega\,\hat n_i\hat n_j/(4\pi)=\delta_{ij}/3$, the
pion moments are
\begin{equation}
\langle\hat n_{-,i}\rangle=\frac{\bar B_{1i}}{3},\qquad
\langle\hat n_{+,i}\rangle=-\frac{\bar B_{2i}}{3},\qquad
\langle\hat n_{-,i}\hat n_{+,j}\rangle=-\frac{\bar C_{ij}}{9}.
\label{eq:pipimom}
\end{equation}
Therefore the event weights are
\begin{align}
w_{\mathbb I\otimes\mathbb I,h}&=h,&
w_{\sigma_i\otimes\mathbb I,h}&=3\hat n_{-,i}h,\nonumber\\
w_{\mathbb I\otimes\sigma_j,h}&=-3\hat n_{+,j}h,&
w_{\sigma_i\otimes\sigma_j,h}&=-9\hat n_{-,i}\hat n_{+,j}h,
\label{eq:moment_decay_weights}
\end{align}
whose averages over the selected sample are the spin--angular moments:
$\langle w_{f,h}\rangle=M_{f,h}$. The slopes $K^{(a)}_{f,h}$, including the
normalization subtraction, thus apply to these weights directly. 

Four combinations of the weights display the leading dipole responses:
\begin{equation}
c=\hat n_-\cdot\hat n_+,\qquad
u_N=(\hat n_-+\hat n_+)\cdot\hat e_\phi,\qquad
u_L=(\hat n_-+\hat n_+)\cdot\hat n,\qquad
t=(\hat n_-\times\hat n_+)\cdot\hat n,
\label{eq:pipi_weights}
\end{equation}
with means $-\mathrm{tr}\,\bar C/9$, $\bar B_{-y}/3$, $\bar B_{-z}/3$ and $-\bar A_{xy}/9$, respectively. The
scalar product $c$ fixes the slope $k=3\langle c\rangle=-\mathrm{tr}\,\bar C/3$ of the opening-angle
distribution. Following section~\ref{sec:dstruct}, the spin moments measured by these means are even under P and $T_N$ for $c$, P even and $T_N$ odd for $u_N$, P odd and $T_N$ even for $u_L$, and odd under both for $t$.
After integration over $\chi$, each of the four means responds at linear order to a single coupling,
$c$ to $\mathrm{Re}\,F_2$, $u_N$ to $\mathrm{Im}\,F_2$, $u_L$ to $\mathrm{Im}\,F_3$ and $t$ to
$\mathrm{Re}\,F_3$. Table~\ref{tab:dict} lists these slopes for the $e^-$ forward tag, together with the response
of the total rate.

\begin{table}[t]
\centering
\small
\caption{Leading $\chi$-integrated $\pi\pi$ responses for the $e^-$ forward tag, for known $\tau$ rest frames
and before pion acceptance cuts. All derivatives are taken at $F_2=F_3=0$ and refer to normalized moments,
except the logarithmic derivative of the rate $\sigma_{\pi\pi}=\mathcal B_\pi^2\sigma$. The slope
$k=3\langle c\rangle$ and the weights $u_N$, $u_L$ and $t$ refer to eq.~\eqref{eq:pipi_weights}.}
\label{tab:dict}
\begin{tabular}{lll}
\toprule
coupling & quantity & linear response\\
\midrule
$\mathrm{Re}\,F_2$ & total rate & $\partial\ln\sigma_{\pi\pi}/\partial\mathrm{Re}\,F_2=2.80$\\
                  & opening-angle slope & $\partial k/\partial\mathrm{Re}\,F_2=1.36$\\
$\mathrm{Im}\,F_2$ & normal single-spin moment & $\partial\langle u_N\rangle/\partial\mathrm{Im}\,F_2=-0.057$\\
$\mathrm{Re}\,F_3$ & transverse triple product & $\partial\langle t\rangle/\partial\mathrm{Re}\,F_3=0.411$\\
$\mathrm{Im}\,F_3$ & longitudinal single-spin moment & $\partial\langle u_L\rangle/\partial\mathrm{Im}\,F_3=0.399$\\
\bottomrule
\end{tabular}
\end{table}

\paragraph{Opening-angle distribution and an entanglement witness.}
The $c=\cos\psi$ of eq.~\eqref{eq:pipi_weights} is the cosine of the angle $\psi$ between the two pion
directions, each taken in its own $\tau$ rest frame and expressed in the common axes. Averaging eq.~\eqref{eq:pipi} over the common orientation of the two directions at
fixed $c$, with the isotropic measure, gives $\langle\hat n_{-,i}\hat n_{+,j}\rangle_c=c\,\delta_{ij}/3$ and
removes the single-spin terms, so that
\begin{equation}
\frac{1}{N}\frac{dN}{dc}=\frac12(1+kc),\qquad
k=-\frac13\,\mathrm{tr}\,\bar C=3\langle c\rangle,
\qquad -1\le c\le1.
\label{eq:psi}
\end{equation}
A slope
$k>1/3$ establishes entanglement, and the pure singlet reaches $k=1$. The same criterion was
proposed for top-quark pairs~\cite{Afik:2020onf} and used there to observe entanglement~\cite{ATLAS:2023fsd}.

\begin{figure}[t]
\centering
\includegraphics[width=0.95\textwidth]{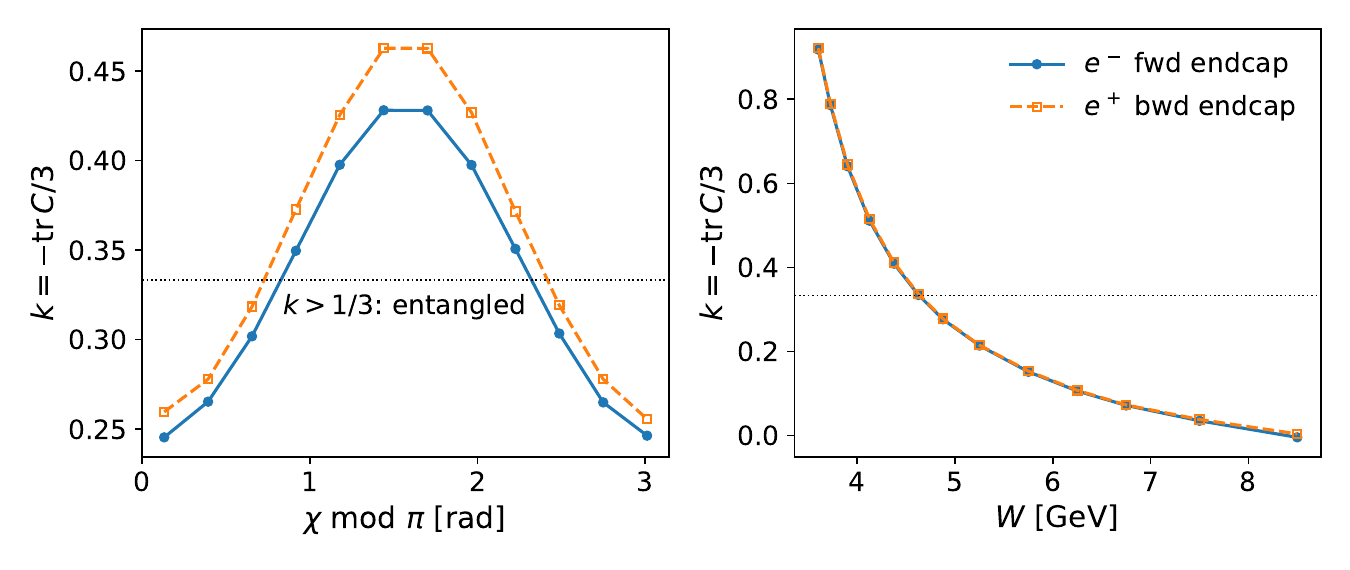}
\caption{Slope $k=-\mathrm{tr}\,\bar C/3$ of the $\pi^-\pi^+$ opening-angle distribution, eq.~\eqref{eq:psi},
in $15^\circ$ bins of $\chi$ mod $\pi$ (left) and in bins of $W$ (right), for the $e^-$ forward and $e^+$
backward endcap tags at the $\tau$ level.
The dotted line marks the entanglement bound $k=1/3$.}
\label{fig:pipislope}
\end{figure}

\begin{table}[t]
\centering
\caption{Opening-angle slope $k=-\mathrm{tr}\,\bar C/3$ selected using production
kinematics, before pion acceptance cuts. The angular intervals refer to $\chi\bmod\pi$, and the threshold
selection is integrated over $\chi$. Values above $1/3$ witness entanglement.}
\label{tab:slope}
\begin{tabular}{lcccc}
\toprule
tag & all $\chi$ & $\chi\in[0,\pi/4)\cup[3\pi/4,\pi)$ & $\chi\in[\pi/4,3\pi/4)$ & $W<3.8$~GeV\\
\midrule
$e^-$ fwd endcap & 0.325 & 0.270 & 0.391 & 0.820\\
$e^+$ bwd endcap & 0.345 & 0.284 & 0.419 & 0.823\\
\bottomrule
\end{tabular}
\end{table}

Figure~\ref{fig:pipislope} resolves the slope in $\chi$ and $W$, and table~\ref{tab:slope} gives it for broad
selections. The slope follows the azimuthal dependence of the correlations.
Near the tag plane the endcap samples have $k=0.27$--$0.28$, whereas perpendicular to it $k=0.39$--$0.42$ and
the witness is satisfied. The inclusive slopes, $0.325$ for the $e^-$ forward tag and $0.345$ for the $e^+$
backward tag, lie on either side of the bound, and the threshold selection $W<3.8$~GeV raises both to about
$0.82$. In the mass bins $k$ decreases monotonically and reaches the bound in the $4.5$--$4.75$~GeV bin,
beyond which the concurrence also vanishes~(figure~\ref{fig:stateW}). Near the tag plane, in contrast, the concurrence detects
entanglement that the witness does not. For the $e^-$ forward tag the first three $15^\circ$ bins next to the
tag plane have $k=0.25$--$0.30$ but concurrence $0.03$--$0.05$. This entanglement resides in the off-diagonal
correlations, with $|\bar C_{xz}|$ up to $0.36$, which the trace ignores: the diagonal part of $\bar C$ alone
describes a separable state in these bins.

For the inclusive $e^-$ forward sample, the normalized diagonal slopes give
\begin{equation}
\left.\frac{\partial k}{\partial\mathrm{Re}\,F_2}\right|_0
=-\frac13\left.\frac{\partial\,\mathrm{tr}\,\bar C}{\partial\mathrm{Re}\,F_2}\right|_0
=1.36.
\end{equation}
Being even under both P and $T_N$, the $\chi$-integrated trace responds at linear order to $\mathrm{Re}\,F_2$
alone. The opening-angle distribution therefore witnesses entanglement and probes the magnetic coupling.

\paragraph{Triple-product distribution and the electric dipole coupling.}
The triple product $t$ of eq.~\eqref{eq:pipi_weights} projects the antisymmetric transverse correlation
$A\equiv A_{xy}=C_{xy}-C_{yx}$, which relates to $\mathrm{Re}\,F_3$. We write $\bar A=\langle A\rangle$ and derive the distribution of $t$ as a deformation of a reference case. For a pair with
vanishing single-spin vectors and correlations, the two pion directions are independent and isotropic in the
$\tau$ rest frames, so that the cross product $\hat n_-\times\hat n_+$ has length $\sin\psi$ and an isotropic
orientation and $t$ follows the reference distribution $p_0(t)=\tfrac12\arccos|t|$. 
The antisymmetric correlation tilts the reference distribution,
\begin{equation}
\frac{1}{N}\frac{dN}{dt}=\frac12\arccos|t|\left(1-\frac{\bar A}{2}t\right),\qquad
\langle t\rangle=-\frac{\bar A}{9},\qquad -1\le t\le1.
\label{eq:tdist}
\end{equation}
For selections on production variables with full decay angular acceptance, the spin state thus enters the $t$
distribution only through $\bar A$. The score $\partial\ln p/\partial\bar A$ of this distribution at $\bar A=0$
is $-t/2$, linear in $t$, so that the mean -9$\langle t\rangle$ is the locally optimal estimator~\cite{Atwood:1991ka,Davier:1992nw,Diehl:1993br} of $\bar A$ from
the $t$ distribution near $\bar A=0$, which is the SM value for $\chi$-integrated samples.

At a fixed production point $\Phi$ the decay distribution has the form of eq.~\eqref{eq:pipi} with the state at
$\Phi$, so that eq.~\eqref{eq:tdist} holds there with $A(\Phi)$ in place of $\bar A$. Weighting $t$ with a
harmonic $h(\chi)$ of the production azimuth and averaging over the sample therefore gives
\begin{equation}
\langle t\,h(\chi)\rangle=-\frac19\langle A(\Phi)\,h(\chi)\rangle,\qquad
\left.\frac{\partial\langle t\,h\rangle}{\partial g_a}\right|_0
=-\frac19\left(K^{(a)}_{C_{xy},h}-K^{(a)}_{C_{yx},h}\right),
\label{eq:pipi_t_response}
\end{equation}
where the slopes $K$ of eq.~\eqref{eq:dipole_normalized} include the change of the selected cross section.
Table~\ref{tab:tmom} lists the SM moments and the slopes for the four tags.

\begin{table}[t]
\centering
\caption{Moments of the pion triple product $t=(\hat n_-\times\hat n_+)\cdot\hat n$ for known $\tau$ rest
frames, with SM values and linear slopes obtained from eq.~\eqref{eq:pipi_t_response}. The slopes include the
normalization term of eq.~\eqref{eq:dipole_normalized}. MC uncertainties of the SM moments are about $10^{-5}$.}
\label{tab:tmom}
\small
\begin{tabular}{lccccc}
\toprule
tag & $\langle t\rangle_{\rm SM}$ & $\langle t\sin2\chi\rangle_{\rm SM}$ &
$\dfrac{\partial\langle t\rangle}{\partial\,\mathrm{Re}\,F_3}$ & $\dfrac{\partial\langle t\cos2\chi\rangle}{\partial\,\mathrm{Re}\,F_3}$ &
$\dfrac{\partial\langle t\sin2\chi\rangle}{\partial\,\mathrm{Re}\,F_2}$\\
\midrule
$e^-$ fwd endcap & $0.000$ & $-0.0235$ & $0.411$ & $0.043$ & $-0.0422$\\
$e^+$ bwd endcap & $0.000$ & $-0.0256$ & $0.407$ & $0.049$ & $-0.0432$\\
$e^-$ barrel & $0.000$ & $-0.0146$ & $0.447$ & $0.030$ & $-0.0320$\\
$e^+$ barrel & $0.000$ & $-0.0155$ & $0.445$ & $0.033$ & $-0.0325$\\
\bottomrule
\end{tabular}
\end{table}

The two selection rules of section~\ref{sec:dstruct} determine which of these moments are populated. The
correlation $A$, and with it $t$, is odd under P and $T_N$. The SM and $\mathrm{Re}\,F_2$, which are even under
both operations, therefore reach $t$ only through the sine harmonics of $\chi$, and $\mathrm{Re}\,F_3$, which is
odd under both, only through the constant and cosine harmonics. Since $A$ is even under the
$\tau^-\leftrightarrow\tau^+$ exchange, the first harmonics are suppressed in addition, which leaves $\sin2\chi$
for the SM and $\mathrm{Re}\,F_2$ and the harmonics $1$ and $\cos2\chi$ for $\mathrm{Re}\,F_3$. 
The imaginary insertions, which change only the single-spin terms, do not enter $t$.

The SM correlation accordingly appears in the $\sin2\chi$ moment, with $\langle t\sin2\chi\rangle_{\rm SM}=-0.0235$
and $-0.0256$ for the endcap tags and about $-0.015$ for the barrel tags. For the $e^-$ forward tag this
corresponds to the Fourier coefficient $2\langle A\sin2\chi\rangle_0\simeq0.423$, whereas the inclusive SM mean
vanishes at the precision of the calculation. The real electric coupling shifts the inclusive mean with slopes
of $0.41$--$0.45$ across the four tags and the $\cos2\chi$ moment with smaller slopes of $0.03$--$0.05$.
The magnetic coupling shifts $\langle t\sin2\chi\rangle$, with slopes between $-0.032$ and $-0.043$ per unit
$\mathrm{Re}\,F_2$. The inclusive mean $\langle t\rangle$ is therefore an EDM observable whose SM value vanishes,
and $\langle t\cos2\chi\rangle$ adds a smaller projection on the same coupling.

\subsection{Statistical sensitivity}
\label{sec:reach}
We now estimate the statistical precision with which the two moments $\langle t\rangle$ and $k$ determine the
real dipole couplings at Belle~II. The estimate assumes known $\tau$ rest frames, full pion acceptance, unit
trigger efficiency and no background. It quantifies the information that the two moments carry and provides the
benchmark for an analysis with reconstructed $\tau$ directions.

The variances follow from the symmetry of eq.~\eqref{eq:pipi}. Every spin-dependent term of this distribution is
odd under the reversal of at least one pion direction, whereas $t^2$, $c^2$ and $tc$ are even under the reversal
of either. The means of these three products therefore take their isotropic values for every spin state,
\begin{equation}
\langle t^2\rangle=\frac29,\qquad\langle c^2\rangle=\frac13,\qquad\langle tc\rangle=0,
\label{eq:pipi_second_moments}
\end{equation}
where the last one vanishes because the interchange of the two pion directions reverses $t$ and leaves $c$
unchanged. The estimators of $\langle t\rangle$ and $k=3\langle c\rangle$ thus have the variances
$(2/9-\langle t\rangle^2)/N$ and $(3-k^2)/N$ for $N$ events, and they are uncorrelated at the SM point, where
$\langle t\rangle=0$. According to table~\ref{tab:dict}, $\langle t\rangle$ responds at linear order only to
$\mathrm{Re}\,F_3$ and $k$ only to $\mathrm{Re}\,F_2$. Since both the covariance and the response of the two
moments are diagonal, a simultaneous fit of the two couplings gives the uncertainties
\begin{equation}
\delta\,\mathrm{Re}\,F_3=\frac{\sqrt{2/9}}{\sqrt N\,\partial\langle t\rangle/\partial\mathrm{Re}\,F_3},\qquad
\delta\,\mathrm{Re}\,F_2=\frac{\sqrt{3-k^2}}{\sqrt N\,\partial k/\partial\mathrm{Re}\,F_2},
\label{eq:pipi_reach}
\end{equation}
each of which equals the uncertainty obtained from its moment alone.

We evaluate eq.~\eqref{eq:pipi_reach} for each tag with $N=\mathcal B_\pi^2\sigma L$ and the cross sections of
table~\ref{tab:tag}, the slopes of $\langle t\rangle$ in table~\ref{tab:tmom}, and the slopes
$\partial k/\partial\mathrm{Re}\,F_2=1.34$--$1.45$ that follow from the diagonal correlations of
tables~\ref{tab:dstruct} and~\ref{tab:dstruct_epbwd}--\ref{tab:dstruct_epbarrel}. The four tags together provide
$1.96\times10^4$ $\pi\pi$ events per ab$^{-1}$, and their combination with inverse-variance weights gives
\begin{equation}
\delta d_\tau=4.5\times10^{-17}\,e\,\mathrm{cm}\left(\frac{1~\mathrm{ab}^{-1}}{L}\right)^{1/2},\qquad
\delta\,\mathrm{Re}\,F_2=8.8\times10^{-3}\left(\frac{1~\mathrm{ab}^{-1}}{L}\right)^{1/2},
\label{eq:pipi_reach_L}
\end{equation}
where $L$ is the integrated luminosity, and
$\delta d_\tau$ corresponds to $\delta\,\mathrm{Re}\,F_3=8.0\times10^{-3}$ through
$F_3=2\mt d_\tau/e$. For the 50~ab$^{-1}$ planned at Belle~II these become
$\delta d_\tau=6.3\times10^{-18}\,e$\,cm and $\delta\,\mathrm{Re}\,F_2=1.2\times10^{-3}$. 

The two moments use the $\chi$-integrated decay correlations. 
An optimal observable analysis~\cite{Atwood:1991ka,Diehl:1993br} or a fit to the full angular distribution, including its $\chi$ dependence, uses more of the information in the events, and could improve the precision on the dipole couplings. This size of improvement depends on how the normalization is treated and on how well the $\tau$ are reconstructed.

The primary aim of this work is to understand how photon polarization shapes the spin state of the $\tau$ pair and how the symmetry properties of its spin correlations distinguish the dipole couplings. While our calculation incorporates the experimental tag acceptance and resolution, the reconstruction of the $\tau$ remains an experimental challenge. The statistical sensitivities studied above should be understood as benchmarks for the information carried by the two decay moments under the idealized assumptions specified above. A dedicated study of the event reconstruction, detector efficiencies, and optimal observables is left for future work.

\section{Conclusions}
\label{sec:concl}
In single-tag two-photon production the detected beam lepton measures, event by event, the plane of linear
polarization of the virtual photon. We used this plane as the azimuthal reference for the spin state of
$\tau$ pairs in $\ee\to\ee\tautau$ at Belle~II. Our calculation of the two-photon-fusion contribution
keeps the exact lepton tensors, the finite photon virtualities and the full helicity density matrices of both
photons, and it gives the spin density matrix of the pair together with its linear response to the dipole
couplings of the $\tau$.

The four tag selections have a total SM cross section of $1.67$~pb. The transverse--transverse interference of
the tagged photon modulates the rate through the second harmonic of the azimuth $\chi$, with a Fourier coefficient
of $0.11$--$0.15$. The spin correlations follow the azimuth more strongly: for the $e^-$ forward tag their largest
Fourier coefficients, $0.21$--$0.37$, exceed that of the rate by factors of $1.5$--$2.6$ and include sine terms,
which the reflection symmetry removes from the rate. The azimuth therefore selects the spin state. The
concurrence of the endcap samples rises from $0.025$--$0.06$ near the tag plane to $0.17$--$0.22$ perpendicular to
it, with a maximum of $0.33$, whereas the inclusive endcap samples, which mix these regions, retain at most $0.024$. Near the tau pair invariant mass threshold
the pairs approach the spin singlet, with $\mathcal C=0.73$--$0.81$ and $m_{12}=1.42$--$1.58$, and satisfy the
CHSH-violation criterion in all four samples. Within one tag sample the SM also populates the antisymmetric
correlation $\bar C_{xz}-\bar C_{zx}$, with opposite signs for the two endcap tags as CP requires, so that a CP
test built from the two tags needs matched acceptances.

The dipole couplings act on distinct components of this state, which their behaviour under space inversion and
naive time reversal determines. The real magnetic coupling changes the yield, with
$\partial\ln\sigma/\partial\mathrm{Re}\,F_2=2.8$, and the normalized spin correlations, so that the shape of
the decay distributions constrains it independently of the normalization. The real electric coupling leaves the
$\chi$-integrated rate unchanged and generates the antisymmetric transverse correlation
$\bar C_{xy}-\bar C_{yx}=-3.7\,\mathrm{Re}\,F_3$ for the endcap tags and about $-4.0\,\mathrm{Re}\,F_3$ for
the barrel tags, which vanishes in the $\chi$-integrated SM state. The imaginary insertions give both $\tau$
leptons single-spin vectors of equal sign, along the production-plane normals for $\mathrm{Im}\,F_2$ and along
the $\tau$ directions for $\mathrm{Im}\,F_3$. 

In the decay channel $\tau^-\tau^+\to\pi^-\nu_\tau\,\pi^+\bar\nu_\tau$, the pion directions in the $\tau$ rest
frames give the spin coefficients directly, and two observables carry the leading information. The first is the
opening angle of the two pions, whose distribution is linear in its cosine with the slope
$k=-\mathrm{tr}\,\bar C/3$. The slope exceeds the entanglement bound $1/3$ for endcap pairs produced perpendicular
to the tag plane, reaches $0.82$ below $W=3.8$~GeV, and responds to the magnetic coupling with
$\partial k/\partial\mathrm{Re}\,F_2=1.34$--$1.45$. The second is the triple product $t$ of the two pion
directions and the $\tau^-$ direction, which projects the antisymmetric transverse correlation $\bar A$. Its
distribution has the closed form $\tfrac12\arccos|t|\,(1-\bar At/2)$, and its mean vanishes in the SM and responds
to the electric coupling with $\partial\langle t\rangle/\partial\mathrm{Re}\,F_3=0.41$--$0.45$, while the SM correlation, which
varies as $\sin2\chi$, appears in $\langle t\sin2\chi\rangle$. 
The two moments are uncorrelated at the SM point, and each responds at linear order to a single coupling. For
the 50~ab$^{-1}$ planned at Belle~II, they give
statistical uncertainties of $6.3\times10^{-18}\,e$\,cm on $d_\tau$,
and of $1.2\times10^{-3}$ on $\mathrm{Re}\,F_2$. 

The measured tag plane allows us to select entangled $\tau$ pair by their production azimuth. The pion angular distributions that reveal how photon polarization shapes this entanglement also distinguish the CP-even magnetic and CP-odd electric dipole contributions at linear order, independently of the overall production rate. Single-tag two-photon production at Belle II thus probes the electromagnetic structure of the $\tau$ with spacelike and nearly real photons, complementing measurements at timelike momentum transfer in $\ee\to\tautau$.

\acknowledgments
The authors thank Professor Ding Yu Shao for insightful discussions on the photon polarization.
This work is supported by National Natural Science Foundation of China under the Grants No.12405121, No.12235008, No.12321005 and 12675136.
\appendix
\section{Density matrix of a virtual photon}
\label{app:rho}
We derive eqs.~\eqref{eq:rho} and \eqref{eq:rhopar} for a single unpolarized lepton line, keeping the
electron mass and the photon virtuality exactly. The
decomposition into photon helicities follows the lepton-tensor formalism of
refs.~\cite{Budnev:1975poe,Schuler:1997ex}, and the phase and normalization choices made below fix the conventions
of the main text.

\subsection{Lepton tensor and polarization basis}
We use the metric $g^{\mu\nu}=\mathrm{diag}(1,-1,-1,-1)$. With
\begin{equation}
q=k-k',\qquad q^2=-Q^2<0,\qquad k^2=k'^2=\me^2,
\end{equation}
the on-shell conditions give
\begin{equation}
k\cdot k'=\me^2+\frac{Q^2}{2},\qquad
k\cdot q=-\frac{Q^2}{2},\qquad k'\cdot q=\frac{Q^2}{2}.
\label{eq:app-onshell}
\end{equation}
For the transition current $J^\mu=\bar u(k')\gamma^\mu u(k)$, the sum over the spins $s$ and $s'$ of the
incoming and the outgoing lepton gives
\begin{align}
L^{\mu\nu}
&=\sum_{s,s'}J^\mu J^{\nu *}
=\Tr\big[(\slashed k'+\me)\gamma^\mu(\slashed k+\me)\gamma^\nu\big]\nonumber\\
&=4\big[k'^\mu k^\nu+k'^\nu k^\mu-g^{\mu\nu}(k\cdot k'-\me^2)\big]
=4\big[k^\mu k'^\nu+k'^\mu k^\nu\big]-2Q^2g^{\mu\nu}.
\label{eq:app-leptontensor}
\end{align}
A positron line gives the same tensor. With eq.~\eqref{eq:app-onshell} the tensor
is conserved, $q_\mu L^{\mu\nu}=L^{\mu\nu}q_\nu=0$.

In a frame in which the photon moves along $+\hat z$ we write
\begin{equation}
q=(\omega,0,0,p_q),\qquad p_q=\sqrt{\omega^2+Q^2},\qquad
k=(E,k_T\cos\phi,k_T\sin\phi,k_z),
\end{equation}
and use the polarization vectors
\begin{equation}
\eps_+=\frac{1}{\sqrt2}(0,-1,-i,0),\qquad
\eps_-=\frac{1}{\sqrt2}(0,+1,-i,0),\qquad
\eps_0=\frac{1}{Q}(p_q,0,0,\omega).
\label{eq:app-polbasis}
\end{equation}
They are orthogonal to $q$ and satisfy $\eps_a^*\cdot\eps_b=\eta_a\delta_{ab}$, with $\eta_\pm=-1$ for the
transverse vectors and $\eta_0=+1$ for the longitudinal one, whose norm is positive because the photon is
spacelike. On the subspace
orthogonal to $q$ they obey the completeness relation
\begin{equation}
g^{\mu\nu}-\frac{q^\mu q^\nu}{q^2}
=\sum_{a=+,-,0}\eta_a\eps_a^{\mu *}\eps_a^\nu.
\label{eq:app-completeness}
\end{equation}
Contracting it with the lepton current and with a conserved hard current $T^\mu$, for which the
$q^\mu q^\nu$ term drops out, gives $J\cdot T=\sum_aj_aM_a$, with the helicity amplitudes $M_a=\eps_a\cdot T$
and the lepton projections $j_a=\eta_a\eps_a^*\cdot J$. The matrix that multiplies $M_aM_b^*$ in the squared
amplitude is therefore
\begin{equation}
\varrho_{ab}=\sum_{s,s'}j_a j_b^*
=\eta_a\eta_b\eps_{a\mu}^* L^{\mu\nu}\eps_{b\nu}.
\label{eq:app-rhoprojection}
\end{equation}
The product $\eta_a\eta_b$ is $+1$ for the transverse--transverse and longitudinal--longitudinal elements and
$-1$ for the transverse--longitudinal ones, so the metric factors fix the sign of the T--L interference in this
amplitude convention.

\subsection{Normalization and positivity}
Because $\eps_a\cdot q=0$, the incoming and outgoing lepton momenta have equal projections,
$\eps_a\cdot k'=\eps_a\cdot k$, and eq.~\eqref{eq:app-rhoprojection} reduces to
\begin{equation}
\varrho_{ab}=\eta_a\eta_b
\left[8c_a c_b^*-2Q^2\eta_a\delta_{ab}\right],\qquad
c_a\equiv\eps_a^*\cdot k.
\label{eq:app-rhocompact}
\end{equation}
The transverse projections follow from eq.~\eqref{eq:app-polbasis},
\begin{equation}
c_+=\frac{k_x-ik_y}{\sqrt2}=\frac{k_T}{\sqrt2}e^{-i\phi},\qquad
c_-=-\frac{k_x+ik_y}{\sqrt2}=-\frac{k_T}{\sqrt2}e^{i\phi}.
\label{eq:app-transverseprojections}
\end{equation}
The longitudinal projection, $c_0\equiv K_L=(p_qE-\omega k_z)/Q$, is a difference of large components when it
is evaluated directly. A stable form follows from the average momentum $\bar k=(k+k')/2=k-q/2$: it satisfies
$\bar k\cdot q=0$ and $\bar k^2=\me^2+Q^2/4$, it has the transverse components of $k$, and its projection is
$\bar k\cdot\eps_0=K_L$. Hence $\bar k=K_L\eps_0+(0,k_T\cos\phi,k_T\sin\phi,0)$ and $\bar k^2=K_L^2-k_T^2$, so that
\begin{equation}
K_L=\sqrt{k_T^2+\me^2+\frac{Q^2}{4}},
\label{eq:app-KL}
\end{equation}
where the positive root applies because $p_q>|\omega|$ and $E>|k_z|$.

Inserting these projections into eq.~\eqref{eq:app-rhocompact} gives the independent elements
\begin{align}
\varrho_{++}&=\varrho_{--}=4k_T^2+2Q^2, &
\varrho_{+-}&=-4k_T^2e^{-2i\phi},\nonumber\\
\varrho_{00}&=8K_L^2-2Q^2=8(k_T^2+\me^2), &
\varrho_{\pm0}&=\mp4\sqrt2\,k_TK_Le^{\mp i\phi},
\end{align}
where the $Q^2$ terms cancel in $\varrho_{00}$ and the factor $\eta_\pm\eta_0=-1$ enters $\varrho_{\pm0}$. The
remaining elements follow from $\varrho_{ba}=\varrho_{ab}^*$. Each azimuthal phase reflects the helicity
difference of the two indices, $e^{\mp2i\phi}$ for a difference of two and $e^{\mp i\phi}$ for a difference of
one, and these phases produce the second and first harmonics of eq.~\eqref{eq:sf}. With $D=2k_T^2+Q^2$ and $P$ and $\delta_m$ as in eq.~\eqref{eq:rhopar}, the T--L elements define
$\kappa=2\sqrt2\,k_TK_L/D$, and eq.~\eqref{eq:app-KL} gives
$\kappa^2=8k_T^2(k_T^2+\me^2+Q^2/4)/D^2=P(1+P+\delta_m)$, as in eq.~\eqref{eq:rhopar}. Dividing all elements by
$2D$ then reproduces eq.~\eqref{eq:rho}.

Since $\varrho$ describes a virtual exchange sourced by the lepton current rather than an asymptotic photon
state, its normalization is a convention. Dividing by $2D=\tfrac12\Tr_T\varrho$ sets the transverse diagonal
elements to unity, while the full trace is $\Tr\varrho=2D(2+2P+\delta_m)$. The transverse block, normalized by
its own trace,
\begin{equation}
\rho_T=\frac12\begin{pmatrix}1&-Pe^{-2i\phi}\\-Pe^{2i\phi}&1\end{pmatrix},
\end{equation}
has eigenvalues $(1\pm P)/2$. Its eigenvectors are the linear polarizations parallel and perpendicular to the
lepton scattering plane, with unnormalized weights $8k_T^2+2Q^2$ and $2Q^2$, so that $P$ is the degree of linear
polarization in that plane.

As a density matrix, $\varrho$ must be positive semidefinite, and this is manifest in
eq.~\eqref{eq:app-rhoprojection}, which writes $\varrho$ as a sum of outer products.
How close $\varrho$ lies to the boundary of positivity becomes explicit after the azimuthal phases are removed by
a unitary rephasing and the basis is changed to
$((|+\rangle+|-\rangle)/\sqrt2,(|+\rangle-|-\rangle)/\sqrt2,|0\rangle)$:
\begin{equation}
\frac{\varrho}{2D}\ \sim\
\begin{pmatrix}
1-P&0&0\\
0&1+P&-\sqrt2\kappa\\
0&-\sqrt2\kappa&2P+\delta_m
\end{pmatrix}.
\end{equation}
For $Q^2>0$ one has $0\le P<1$, and the lower block has the determinant
$(1+P)(2P+\delta_m)-2\kappa^2=\delta_m(1-P)\ge0$. Hence $\det(\varrho/2D)=\delta_m(1-P)^2$, or
$\det\varrho=32\me^2Q^4$, which is suppressed by the electron mass. For $\me=0$ the eigenvalues of $\varrho/(2D)$
are $0$, $1-P$ and $1+3P$, and the massless QED matrix lies on the boundary of positivity. Rescaling its
interference elements independently of its diagonal elements can therefore produce a matrix that is not
positive.

\section{Helicity amplitudes and \texorpdfstring{$\tau$}{tau} decays}
\label{app:amp}
\paragraph{Amplitudes.} The amplitude for $\gamma^*(q_1,a)\gamma^*(q_2,b)\to\tau^-(p_1,\lambda)\tau^+(p_2,\bar\lambda)$,
with $\tau$ spin labels $\lambda$ and $\bar\lambda$, is
\begin{multline}
M_{ab;\lambda\bar\lambda}=\bar u(p_1,\lambda)\Big[\Gamma(\eps_a,q_1)\,\frac{\slashed p_1-\slashed q_1+\mt}{(p_1-q_1)^2-\mt^2}\,\Gamma(\eps_b,q_2)\\
+\Gamma(\eps_b,q_2)\,\frac{\slashed p_1-\slashed q_2+\mt}{(p_1-q_2)^2-\mt^2}\,\Gamma(\eps_a,q_1)\Big]v(p_2,\bar\lambda),
\end{multline}
with $\Gamma(\eps,q)=\eps_\mu\Gamma^\mu(q)$ of eq.~\eqref{eq:vertex}, while the couplings and the photon
propagators are contained in the prefactor of eq.~\eqref{eq:xsec}. We evaluate it in the $\gaga$ rest frame
with $q_1$ along $+\hat z$, which is the axis $\hat z^*$ of eq.~\eqref{eq:axes}, and with the $\tau^-$ at polar
angle $\theta$ and azimuth 0. The photon polarization vectors are those of appendix~\ref{app:rho}. The $\tau^-$ is
described by helicity spinors along its momentum $(\theta,0)$, and the $v$ spinors of the $\tau^+$ are built from
two-component helicity states along its own momentum $(\pi-\theta,\pi)$. Since a $v$ spinor carries the opposite
physical spin, $\bar\lambda$ is the $\tau^+$ spin projection on $\hat n$, as $\lambda$ is for the $\tau^-$. 
 The labels $\lambda\bar\lambda=(++,+-,-+,--)$ are therefore directly the spin states $i$ of eq.~\eqref{eq:R} in the common
axes of eq.~\eqref{eq:axes}, and they enter the Fano decomposition without a further rotation. 
Our amplitudes agree to within $2\times10^{-15}$ with an independent implementation, which reproduces the analytic results of ref.~\cite{Shao:2023bga}. 
The Ward identities  $q_i\cdot M=0$ are satisfied to the same numerical precision for each coupling separately.

\paragraph{Two-body pion decays.}
For a massless neutrino the pion carries the fixed rest-frame momentum $p_\pi^*=(\mt^2-m_\pi^2)/(2\mt)$, so
each decay is described by the pion direction $\hat n_\mp$ alone. The decay operators $\Sigma_\mp$ of
eq.~\eqref{eq:pipi_factorization} act on the spin components in the common axes of eq.~\eqref{eq:axes}, and
their linear terms average to zero over the pion direction,
\begin{equation}
\int\frac{d\Omega_\mp}{4\pi}\,\Sigma_\mp(\Omega_\mp)=\mathbb I.
\label{eq:app_pion_decay_matrices}
\end{equation}
Each $\Sigma_\mp$ is moreover positive semidefinite, with eigenvalues 0 and 2. Hence
$\Tr[\rho(\Sigma_-\otimes\Sigma_+)]/(4\pi)^2$ is the angular probability density of the two pions at fixed
production kinematics and integrates to $\Tr\rho=1$, so that multiplying it by $\mathcal B_\pi^2d\sigma$ gives
eq.~\eqref{eq:pipi_factorization} without a further spin factor. The opposite signs of the two analyzers follow
from angular-momentum conservation. The pion is spinless and the orbital angular momentum has no component along
the decay axis, so the spin projection of the $\tau$ on that axis equals that of the neutrino, which moves
opposite to the pion. With a left-handed $\nu_\tau$ the $\pi^-$ is therefore emitted preferentially along the
$\tau^-$ spin, and with a right-handed $\bar\nu_\tau$ the $\pi^+$ opposite to the $\tau^+$ spin.

Laboratory momenta are obtained by rotating each pion momentum from the spin axes into the axes of the
two-photon frame, boosting it with the momentum of its $\tau$ and transforming the result to the laboratory. The
inverse pure boosts define the rest-frame axes used in section~\ref{sec:pipi}.

\section{CP relations between the $e^+$ and $e^-$ tags}
\label{app:cp}
We work in the $\ee$ c.m.\ frame with the $e^-$ beam along $+\hat z$. CP maps a lepton of momentum $\bm k$ onto
its antiparticle with momentum $-\bm k$. It therefore maps the initial state onto itself and a tagged $e^-$ at
polar angle $\theta$ onto a tagged $e^+$ at $\pi-\theta$. The photon of the $e^-$ line becomes the photon of the
$e^+$ line with reversed momentum, and the $\tau^-$ at $\bm p$ becomes a $\tau^+$ at $-\bm p$. Since the two
photons and the two $\tau$ leptons are back to back in the $\gaga$ rest frame, the photon from the $e^-$ beam of
the image event still points along $\hat z^*$ and its $\tau^-$ still moves along $\hat n$, so that the spin axes $(\hat e_\theta,\hat e_\phi,\hat n)$ of eq.~\eqref{eq:axes} are
unchanged. Since spins are axial vectors, P leaves them unchanged, while C exchanges the $\tau^-$ and $\tau^+$
spins. In this basis CP thus acts as
\begin{equation}
\bm B_1\to\bm B_2,\qquad \bm B_2\to\bm B_1,\qquad C_{ij}\to C_{ji}.
\end{equation}
The azimuthal harmonics transform as well. Let $\chi_\mp$ denote the azimuths of the $\tau^\mp$ in the tag frame of section~\ref{sec:sim}, with $\chi\equiv\chi_-$. Under CP, both $\hat z$ and $\hat x$ reverse sign, so that $\chi_-^{CP}=-\chi_+\pmod{2\pi}$. If the two $\tau$ leptons have opposite transverse momenta in the tag frame, as for a collinear target photon, this reduces to $\chi\to\pi-\chi$,  under which $\cos2\chi$ and
$\sin\chi$ are even and $\cos\chi$ and $\sin2\chi$ are odd. Responses to the CP-even coupling $F_2$ follow the same map, and
responses to the CP-odd coupling $F_3$ acquire an additional sign. In particular, $C_{xz}-C_{zx}$ changes sign, so
that the SM value found in section~\ref{sec:taustate} has opposite signs in CP-image samples.

At the asymmetric SuperKEKB collider the laboratory acceptances of the $e^-$ forward and $e^+$ backward endcap
tags are not CP images of each other. We therefore test these relations with a selection defined in the c.m.\
frame and common to both tags: the tag lies $20^\circ$--$50^\circ$ from its own beam and has $E>1.5$~GeV, and the
other lepton is vetoed if it has $E>0.5$~GeV and lies more than $10^\circ$ from its beam. Without detector
smearing and with $3\times10^7$ points per tag, the two samples give $\sigma=0.5538(1)$ and $0.5537(1)$~pb,
$\langle\cos2\chi\rangle=0.0718(2)$ and $0.0717(2)$, and
\begin{equation}
\bar C(e^-)=\begin{pmatrix}-0.199&0.000&-0.083\\0.000&-0.336&-0.000\\0.083&0.000&-0.455\end{pmatrix},\quad
\bar C(e^+)=\begin{pmatrix}-0.199&0.000&0.083\\0.000&-0.336&-0.000\\-0.083&0.000&-0.455\end{pmatrix},
\end{equation}
so that $\bar C(e^-)=\bar C(e^+)^T$ within the MC uncertainties. A CP-odd analysis can
therefore use this common window or reweight one tag sample to the c.m.\ acceptance of the other.

\section{Dipole responses for the $e^+$ endcap tag and barrel tags}
\label{app:dstruct_tags}
Tables~\ref{tab:dstruct_epbwd}--\ref{tab:dstruct_epbarrel} give the linear responses for the $e^+$ backward
endcap and the two barrel tags.  As in tables~\ref{tab:dstruct}--\ref{tab:dstruct_im}, we retain the full photon density matrices and calculate the normalized-moment slopes using eq.~\eqref{eq:dipole_normalized}, with both terms evaluated from the same events. All three samples
use the laboratory selections of section~\ref{sec:sim}, which are not CP images of the corresponding $e^-$
selections.

\begin{table}[!htbp]
\centering
\small
\caption{Linear responses for the $e^+$ backward endcap tag at the $\tau$ level, arranged as
tables~\ref{tab:dstruct}--\ref{tab:dstruct_im} and with their conventions: $\mathrm{Re}\,F_2$ (top),
$\mathrm{Re}\,F_3$ (middle) and the imaginary insertions (bottom). 
}
\label{tab:dstruct_epbwd}

\begin{tabular}{lrrrrr@{\hspace{1.6em}}rrrrr}
\toprule
 & \multicolumn{5}{c}{$\Dr^{(\mathrm{Re}\,F_2)}$} & \multicolumn{5}{c}{$K^{(\mathrm{Re}\,F_2)}$}\\
\cmidrule(lr){2-6}\cmidrule(lr){7-11}
 & $1$ & $\cos\chi$ & $\sin\chi$ & $\cos2\chi$ & $\sin2\chi$ & $1$ & $\cos\chi$ & $\sin\chi$ & $\cos2\chi$ & $\sin2\chi$\\
\midrule
rate & $2.83$ &  &  &  &  &  &  &  & $-0.22$ & \\
$C_{xx}$ & $-2.51$ &  &  & $0.09$ &  & $-1.92$ &  &  & $-0.15$ & \\
$C_{yy}$ & $-2.72$ &  &  & $-0.07$ &  & $-1.74$ &  &  & $-0.19$ & \\
$C_{zz}$ & $-1.72$ &  &  &  &  & $-0.37$ &  &  & $0.12$ & \\
$S_{xy}$ &  &  & $0.25$ &  &  &  &  & $-0.12$ &  & \\
$A_{xy}$ &  &  &  &  & $1.04$ &  &  &  &  & $0.39$\\
$S_{xz}$ &  & $0.25$ &  &  &  &  & $-0.33$ &  &  & \\
$A_{xz}$ & $0.50$ &  &  & $1.44$ &  & $0.10$ &  &  & $0.33$ & \\
$S_{yz}$ &  &  &  &  & $0.22$ &  &  &  &  & $0.83$\\
$A_{yz}$ &  &  & $-0.98$ &  &  &  &  & $-0.28$ &  & \\
\bottomrule
\end{tabular}

\bigskip
\begin{tabular}{lrrrrr}
\toprule
 & \multicolumn{5}{c}{$\Dr^{(\mathrm{Re}\,F_3)}$}\\
\cmidrule(lr){2-6}
 & $1$ & $\cos\chi$ & $\sin\chi$ & $\cos2\chi$ & $\sin2\chi$\\
\midrule
$C_{xx}$ &  &  &  &  & $-0.21$\\
$C_{yy}$ &  &  &  &  & $-0.29$\\
$C_{zz}$ &  &  &  &  & $-0.08$\\
$S_{xy}$ &  &  &  &  & \\
$A_{xy}$ & $-3.67$ &  &  & $-0.44$ & \\
$S_{xz}$ &  &  & $-0.19$ &  & \\
$A_{xz}$ &  &  &  &  & $1.10$\\
$S_{yz}$ & $-0.06$ &  &  & $-0.36$ & \\
$A_{yz}$ &  & $0.44$ &  &  & \\
\bottomrule
\end{tabular}

\bigskip
\begin{tabular}{lrrrrr@{\hspace{1.6em}}rrrrr}
\toprule
 & \multicolumn{5}{c}{$\Dr^{(\mathrm{Im}\,F_2)}$} & \multicolumn{5}{c}{$\Dr^{(\mathrm{Im}\,F_3)}$}\\
\cmidrule(lr){2-6}\cmidrule(lr){7-11}
 & $1$ & $\cos\chi$ & $\sin\chi$ & $\cos2\chi$ & $\sin2\chi$ & $1$ & $\cos\chi$ & $\sin\chi$ & $\cos2\chi$ & $\sin2\chi$\\
\midrule
$B_{+x}$ &  &  &  &  & $-0.65$ & $0.16$ &  &  & $0.36$ & \\
$B_{-x}$ &  &  & $0.25$ &  &  &  & $-0.68$ &  &  & \\
$B_{+y}$ &  & $-0.43$ &  &  &  &  &  & $-0.17$ &  & \\
$B_{-y}$ & $0.22$ &  &  & $0.65$ &  &  &  &  &  & $1.10$\\
$B_{+z}$ &  &  & $0.10$ &  &  &  & $-0.10$ &  &  & \\
$B_{-z}$ &  &  &  &  & $-0.17$ & $1.20$ &  &  & $0.44$ & \\
\bottomrule
\end{tabular}
\end{table}
\clearpage

\begin{table}[!htbp]
\centering
\small
\caption{As table~\ref{tab:dstruct_epbwd}, for the $e^-$ barrel tag.}
\label{tab:dstruct_embarrel}
\setlength{\tabcolsep}{5pt}
\begin{tabular}{lrrrrr@{\hspace{1.6em}}rrrrr}
\toprule
 & \multicolumn{5}{c}{$\Dr^{(\mathrm{Re}\,F_2)}$} & \multicolumn{5}{c}{$K^{(\mathrm{Re}\,F_2)}$}\\
\cmidrule(lr){2-6}\cmidrule(lr){7-11}
 & $1$ & $\cos\chi$ & $\sin\chi$ & $\cos2\chi$ & $\sin2\chi$ & $1$ & $\cos\chi$ & $\sin\chi$ & $\cos2\chi$ & $\sin2\chi$\\
\midrule
rate & $2.86$ &  &  &  &  &  &  &  & $-0.16$ & \\
$C_{xx}$ & $-2.83$ &  &  & $0.10$ &  & $-2.13$ &  &  & $-0.11$ & \\
$C_{yy}$ & $-2.80$ &  &  & $-0.10$ &  & $-1.89$ &  &  & $-0.11$ & \\
$C_{zz}$ & $-1.50$ &  &  &  &  & $-0.33$ &  &  & $0.06$ & \\
$S_{xy}$ &  &  & $0.13$ &  &  &  &  & $-0.15$ &  & \\
$A_{xy}$ &  &  &  &  & $0.66$ &  &  &  &  & $0.29$\\
$S_{xz}$ &  & $-0.21$ &  &  &  &  & $0.43$ &  &  & \\
$A_{xz}$ & $-1.42$ &  &  & $-0.95$ &  & $-0.33$ &  &  & $-0.25$ & \\
$S_{yz}$ &  &  &  &  & $-0.31$ &  &  &  &  & $-0.63$\\
$A_{yz}$ &  &  & $1.23$ &  &  &  &  & $0.41$ &  & \\
\bottomrule
\end{tabular}

\bigskip
\begin{tabular}{lrrrrr}
\toprule
 & \multicolumn{5}{c}{$\Dr^{(\mathrm{Re}\,F_3)}$}\\
\cmidrule(lr){2-6}
 & $1$ & $\cos\chi$ & $\sin\chi$ & $\cos2\chi$ & $\sin2\chi$\\
\midrule
$C_{xx}$ &  &  &  &  & $-0.15$\\
$C_{yy}$ &  &  &  &  & $-0.21$\\
$C_{zz}$ &  &  &  &  & $-0.06$\\
$S_{xy}$ &  & $-0.07$ &  &  & \\
$A_{xy}$ & $-4.02$ &  &  & $-0.27$ & \\
$S_{xz}$ &  &  & $0.28$ &  & \\
$A_{xz}$ &  &  &  &  & $-0.81$\\
$S_{yz}$ & $0.26$ &  &  & $0.28$ & \\
$A_{yz}$ &  & $-0.53$ &  &  & \\
\bottomrule
\end{tabular}

\bigskip
\begin{tabular}{lrrrrr@{\hspace{1.6em}}rrrrr}
\toprule
 & \multicolumn{5}{c}{$\Dr^{(\mathrm{Im}\,F_2)}$} & \multicolumn{5}{c}{$\Dr^{(\mathrm{Im}\,F_3)}$}\\
\cmidrule(lr){2-6}\cmidrule(lr){7-11}
 & $1$ & $\cos\chi$ & $\sin\chi$ & $\cos2\chi$ & $\sin2\chi$ & $1$ & $\cos\chi$ & $\sin\chi$ & $\cos2\chi$ & $\sin2\chi$\\
\midrule
$B_{+x}$ &  &  &  &  & $0.53$ & $-0.48$ &  &  & $-0.28$ & \\
$B_{-x}$ &  &  & $-0.26$ &  &  &  & $0.93$ &  &  & \\
$B_{+y}$ &  & $0.65$ &  &  &  &  &  & $0.19$ &  & \\
$B_{-y}$ & $-0.65$ &  &  & $-0.46$ &  &  &  &  &  & $-0.81$\\
$B_{+z}$ &  &  & $0.15$ &  &  &  & $-0.14$ &  &  & \\
$B_{-z}$ &  &  &  &  & $-0.09$ & $1.13$ &  &  & $0.27$ & \\
\bottomrule
\end{tabular}
\end{table}
\clearpage

\begin{table}[!htbp]
\centering
\small
\caption{As table~\ref{tab:dstruct_epbwd}, for the $e^+$ barrel tag.}
\label{tab:dstruct_epbarrel}
\setlength{\tabcolsep}{5pt}
\begin{tabular}{lrrrrr@{\hspace{1.6em}}rrrrr}
\toprule
 & \multicolumn{5}{c}{$\Dr^{(\mathrm{Re}\,F_2)}$} & \multicolumn{5}{c}{$K^{(\mathrm{Re}\,F_2)}$}\\
\cmidrule(lr){2-6}\cmidrule(lr){7-11}
 & $1$ & $\cos\chi$ & $\sin\chi$ & $\cos2\chi$ & $\sin2\chi$ & $1$ & $\cos\chi$ & $\sin\chi$ & $\cos2\chi$ & $\sin2\chi$\\
\midrule
rate & $2.88$ &  &  &  &  &  &  &  & $-0.17$ & \\
$C_{xx}$ & $-2.90$ &  &  & $0.09$ &  & $-2.11$ &  &  & $-0.12$ & \\
$C_{yy}$ & $-2.80$ &  &  & $-0.12$ &  & $-1.88$ &  &  & $-0.12$ & \\
$C_{zz}$ & $-1.52$ &  &  &  &  & $-0.32$ &  &  & $0.07$ & \\
$S_{xy}$ &  &  & $0.11$ &  &  &  &  & $-0.16$ &  & \\
$A_{xy}$ &  &  &  &  & $0.69$ &  &  &  &  & $0.29$\\
$S_{xz}$ &  & $0.22$ &  &  &  &  & $-0.46$ &  &  & \\
$A_{xz}$ & $1.53$ &  &  & $1.00$ &  & $0.34$ &  &  & $0.25$ & \\
$S_{yz}$ &  &  &  &  & $0.32$ &  &  &  &  & $0.65$\\
$A_{yz}$ &  &  & $-1.32$ &  &  &  &  & $-0.43$ &  & \\
\bottomrule
\end{tabular}

\bigskip
\begin{tabular}{lrrrrr}
\toprule
 & \multicolumn{5}{c}{$\Dr^{(\mathrm{Re}\,F_3)}$}\\
\cmidrule(lr){2-6}
 & $1$ & $\cos\chi$ & $\sin\chi$ & $\cos2\chi$ & $\sin2\chi$\\
\midrule
$C_{xx}$ &  &  &  &  & $-0.15$\\
$C_{yy}$ &  &  &  &  & $-0.22$\\
$C_{zz}$ &  &  &  &  & $-0.06$\\
$S_{xy}$ &  & $-0.07$ &  &  & \\
$A_{xy}$ & $-4.01$ &  &  & $-0.30$ & \\
$S_{xz}$ &  &  & $-0.29$ &  & \\
$A_{xz}$ &  &  &  &  & $0.85$\\
$S_{yz}$ & $-0.28$ &  &  & $-0.29$ & \\
$A_{yz}$ &  & $0.58$ &  &  & \\
\bottomrule
\end{tabular}

\bigskip
\begin{tabular}{lrrrrr@{\hspace{1.6em}}rrrrr}
\toprule
 & \multicolumn{5}{c}{$\Dr^{(\mathrm{Im}\,F_2)}$} & \multicolumn{5}{c}{$\Dr^{(\mathrm{Im}\,F_3)}$}\\
\cmidrule(lr){2-6}\cmidrule(lr){7-11}
 & $1$ & $\cos\chi$ & $\sin\chi$ & $\cos2\chi$ & $\sin2\chi$ & $1$ & $\cos\chi$ & $\sin\chi$ & $\cos2\chi$ & $\sin2\chi$\\
\midrule
$B_{+x}$ &  &  &  &  & $-0.55$ & $0.51$ &  &  & $0.29$ & \\
$B_{-x}$ &  &  & $0.27$ &  &  &  & $-1.01$ &  &  & \\
$B_{+y}$ &  & $-0.69$ &  &  &  &  &  & $-0.19$ &  & \\
$B_{-y}$ & $0.71$ &  &  & $0.48$ &  &  &  &  &  & $0.85$\\
$B_{+z}$ &  &  & $0.15$ &  &  &  & $-0.15$ &  &  & \\
$B_{-z}$ &  &  &  &  & $-0.09$ & $1.12$ &  &  & $0.30$ & \\
\bottomrule
\end{tabular}
\end{table}
\clearpage


\bibliographystyle{unsrtnat}
\bibliography{bib}

\end{document}